\documentclass[12pt]{article}

\AtBeginDocument{
	\addtocontents{toc}{\normalsize}
}
\pdfoutput=1

\usepackage{amsmath,amssymb,amsfonts,amsthm,amscd,mathrsfs}
\usepackage{esvect}
\usepackage{xcolor}
\definecolor{darkblue}{rgb}{0.1,0.1,.7}
\usepackage[]{version}
\usepackage[]{graphicx}
\usepackage[]{latexsym}
\usepackage{geometry}
\usepackage[all,cmtip]{xy}

\usepackage[margin=10pt,font=small,labelfont=bf]{caption}
\usepackage{ifthen}
\usepackage{soul}
\usepackage{tikz}
\usepackage{array,mathrsfs,amsfonts,yfonts,dsfont,bbm,colonequals}
\usepackage[nodisplayskipstretch]{setspace}
\usepackage{dsfont}
\usepackage{cite}
\usepackage{xspace}
\usepackage{empheq}
\usepackage{extarrows}

\usepackage{xcolor}
\usepackage[colorlinks, linkcolor=darkblue, citecolor=darkblue, urlcolor=darkblue, linktocpage]{hyperref} 

\usepackage{subcaption}
\usepackage[utf8]{inputenc}
\usepackage{setspace}
\usepackage{float, graphicx}
\usepackage{booktabs,multirow}

\usepackage{xcolor}
\usepackage{tikz}
\usetikzlibrary{arrows.meta,decorations.pathreplacing,calligraphy}

\definecolor{okgreen}{HTML}{2E7D32}   
\definecolor{qamber}{HTML}{B26A00}    
\colorlet{okband}{okgreen!12}         
\colorlet{qband}{qamber!14}           

\usepackage{amsthm}

\theoremstyle{plain}
\newtheorem{theorem}{Theorem}[section]
\newtheorem{result}[theorem]{Result}

\newtheorem{corollary}[theorem]{Corollary}
\numberwithin{equation}{section}

\newcommand{\be}{\begin{equation}}
\newcommand{\ee}{\end{equation}}
\newcommand{\bea}{\begin{eqnarray}}
\newcommand{\eea}{\end{eqnarray}}
\newcommand{\ba}{\begin{equation}\begin{aligned}}
\newcommand{\ea}{\end{aligned}\end{equation}}

\catcode`,\active

\catcode`\,12

\catcode`\,12

\usepackage{cancel}

\begin{document}
	
	\vspace*{-.6in} \thispagestyle{empty}
	\begin{flushright}
	\end{flushright}
	\vspace{1cm} {\Large
		\begin{center}
			{\bf Back to the chiral Bootstrap}\\
	\end{center}}
	\vspace{1cm}
	\begin{center}
		{\bfseries Ant\'onio Antunes,\textsuperscript{$T$}
		Vasco Gon\c{c}alves,\textsuperscript{$W$}
		Gon\c{c}alo Lage\textsuperscript{$W$}}\\[1cm]
		{\small
		\textsuperscript{$T$}\emph{Laboratoire de Physique, \'Ecole Normale Sup\'erieure,}\\
		\emph{Universit{\'e} PSL, CNRS, Sorbonne Universit{\'e}, Universit{\'e} Paris Cit{\'e},}\\
		\emph{24 rue Lhomond, F-75005 Paris, France}\\[0.4em]
		\textsuperscript{$W$}\emph{Centro de F\'isica do Porto e Departamento de F\'isica e Astronomia,}\\
		\emph{Faculdade de Ci\^encias da Universidade do Porto, Porto 4169-007, Portugal}\\[0.4em]
		\texttt{antonio.antunes[at]ens.fr},\enspace
		\texttt{vasco.dfg[at]gmail.com},\enspace
		\texttt{up202107644[at]edu.fc.up.pt}}
	\end{center}

	\vspace{8mm}
	
	\begin{abstract}
 \vspace{2mm}
   We revisit the Bootstrap approach to chiral algebras of 2d CFTs. We prove complete classification results for $\mathcal{W}$-algebras at low number of generators as well as partial classification results for an arbitrary number of generators. Based on these results and on the explicit constructions known in the literature, we conjecture a maximum spin of 8 for the first strong generator of a generic/deformable bosonic chiral algebra. The classification results can be applied to exclude certain enhanced chiral symmetries of putative $c>1$ Virasoro CFTs obtained in conformal perturbation theory as IR fixed points of coupled rational CFTs. Proving the spin-8 conjecture and using some mild physical assumptions would guarantee that the candidate CFTs have only Virasoro symmetry.   
	\end{abstract}
	\vspace{2in}

	\newpage
	
	{
		\setlength{\parskip}{0.05in}
		\tableofcontents
		\renewcommand{\baselinestretch}{1.0}\normalsize
	}
	
	
	\setlength{\parskip}{0.1in}
 \setlength{\abovedisplayskip}{15pt}
 \setlength{\belowdisplayskip}{15pt}
 \setlength{\belowdisplayshortskip}{15pt}
 \setlength{\abovedisplayshortskip}{15pt}
 
	
	\bigskip \bigskip
    \newpage
    \section{Introduction}
Cardy's formula tells us that 2d CFTs with $c>1$ have an infinite number of Virasoro ($\mathcal{V}$) primary operators with a density \cite{Cardy_operatorContent,Collier:2019weq} 
\begin{equation}
\label{cardy}
    \rho(\Delta)=
    \exp\!\left[2\pi\sqrt{\frac{(c-1)\Delta}{3}}
        +\mathcal{O}(\log\Delta)\right]\,,
    \qquad \Delta\to\infty\,,
\end{equation}
which grows exponentially in the square root of the dimension. There are therefore two avenues to pursue to study such CFTs
\begin{enumerate}
    \item Attempt to study irrational CFTs with an infinite number of $\mathcal{V}$-primaries, in analogy with higher-dimensional CFT.
    \item Find additional conserved currents which enhance the chiral algebra ($\mathcal{A}$) of the theory and reorganize the spectrum into finitely many $\mathcal{A}$-primaries, i.e. study rational CFTs (RCFTs) \cite{Original2dcft,Vafa:1988ag,rational,Moore:Seiberg}.\footnote{Of course, having additional currents does not guarantee rationality. Irrational theories with chiral symmetry $\mathcal{A}\supset\mathcal{V}$ are an equally viable alternative, and are known to occur for example in the presence of spin-1 currents or of enough supersymmetry. }
\end{enumerate}

Historically, the majority of the effort in the study of 2d CFTs has gone
in direction $2$, but a recent revival of the bootstrap approach to CFT~\cite{Rattazzi:2008pe,Rychkov_history}
has reignited the pursuit of direction $1$. In particular, assuming
$c>1$, unitarity, and the existence of a twist gap (i.e. that the chiral
algebra is $\mathcal{V}$ and that there is no accumulation of almost
conserved currents at large spin), has allowed to prove the existence of
double-twist like trajectories of operators
\cite{Kusuki2019,Collier:2018exn,KusukiMiyaji2019}, of universal behavior
of OPE coefficients
\cite{CardyMaloneyMaxfield2017,DasDattaPal2018,Collier:2019weq}, of the
existence of exponentially many operators in arbitrary small twist
windows \cite{PalQiao2025,PalQiaoVanRees2025,Dey2026}, and many other
results
\cite{collier2016modularbootstraprevisited,BenjaminOoguriShaoWang2019,Maxfield2019,GhoshMaxfieldTuriaci2020,Pal:2022vqc}.
However, the existence of CFTs satisfying these assumptions has not
been clearly established
\cite{Kousvos:2024dlz,KousvosPiazzaVichi2026,FerragattaRussoVanRees2026}!

A pragmatic approach, that of coupling RCFTs and finding IR fixed points, originally considered in \cite{Dotsenko:1998gyp,DotsenkoNguyenSantachiara2001} and revisited in \cite{Antunes_1,Antunes2,AntunesSuchel2025,Antunes_Junchen} provides candidate CFTs which are naturally expected to have $\mathcal{A}=\mathcal{V}$ (and perhaps even a twist gap). In fact, the recent approach provides families of such candidate CFTs which are arbitrarily weakly coupled, and in which one can therefore systematically determine whether additional conserved currents are present which could enhance the chiral algebra to $\mathcal{A}>\mathcal{V}$. However, this determination is done by exhaustive enumeration of currents and determination that their anomalous dimensions are non-vanishing, and therefore must stop at some finite spin $J^*$.\footnote{In the original papers \cite{Antunes_1,Antunes2}, $J^*=10$. With the use of LLMs, there are preliminary results with $J^*\geq20$.} Therefore, understanding the space of chiral algebras $\mathcal{A}>\mathcal{V}$ can be a powerful tool to establish whether a given candidate theory is a Virasoro CFT. Indeed, proving the following two statements 

\begin{itemize}
   \item \textit{i) In the weakly coupled candidate CFTs the first Virasoro primary current has spin at least $J^*$.}
   \item \textit{ii) In the relevant range of central charges, any consistent chiral algebra $\mathcal{A}$ must have a generator with spin strictly smaller than $J'$.}
\end{itemize}
with $J'\leq J^*$, would establish that $\mathcal{A}=\mathcal{V}$, i.e. that we have a $c>1$ Virasoro CFT. The second step invites us to go full-circle and to try to Bootstrap the chiral algebras $\mathcal{A}$ themselves. This is a lot simpler than to bootstrap a full CFT as the chiral sector is closed under OPE and complex analysis dictates that the holomorphic correlation functions of the currents live in some finite dimensional space of functions. In fact, one of the earliest successes of the Bootstrap is the discovery of the $\mathcal{W}_3$ algebra by Zamolodchikov \cite{Zamolodchikov_W}.  

In this paper, we will revisit the bootstrap approach to chiral algebras, with the ambitious goal of establishing statement ii). We will not be able to prove this class of statements in full generality, but we will establish them when the number of currents $N_{\rm{curr}}$ is fixed, or when it is unbounded but the distribution of currents satisfies certain constraints. Combining this knowledge with the extensive set of examples produced in the literature over many decades, we are lead to formulate the ``Spin-8 conjecture''
\begin{center}
    \textit{The first non-trivial current of a generic bosonic chiral algebra has spin at most 8.}
\end{center}
The qualificative \textit{generic} or \textit{deformable}, which means that the algebra is consistent for any value of the central charge, is crucial here. Indeed, exceptional algebras, which are consistent only for finitely many values of the central charge, can exhibit arbitrarily large spin gaps as we will review. From the point of view of the weakly coupled candidate CFTs, if one assumes that perturbation theory is valid for some small but finite value of the coupling, then there will be infinitely many values of the central charge (and in fact a small but finite interval), where the set of conserved currents is completely determined by the perturbative results, meaning that an algebra $\mathcal{A}$ governing such theories must be generic.\footnote{It is easy to see, by using the constructive approach we follow in this paper, that if a chiral algebra is consistent in any small interval of $c$ it must be consistent for all $c$.} Because the exhaustive calculations of \cite{Antunes_1} reached $J^*=10$, an obvious corollary of proving the ``Spin-8 conjecture'' would be that the proposed CFTs have $\mathcal{A}=\mathcal{V}$.

\medskip 

The rest of the paper is organized as follows. In Section~\ref{sec:review} we review the Jacobi identity approach to $\mathcal{W}$-algebras: the mode algebra of quasi-primary fields, the counting of Virasoro primaries, the Virasoro block coefficients $\chi$ and their large $c$ limit. In Section~\ref{section_twog} we apply it to algebras with a single generator besides the stress tensor and show that they are exceptional unless its spin $\delta\in\{3,4,6\}$. In Section~\ref{sec:multiplet} we consider multiplets of generators of the same spin showing that no algebras of this type can be generic. Section~\ref{sec:general} deals with general $\mathcal{W}$-algebras: we derive bounds on the spin of the first generator from a subset of Jacobi identities involving the lowest spin generators, review the Bowcock--Watts classification of reductive algebras, discuss examples of non-freely generated algebras and formulate the spin-8 conjecture. In Section~\ref{sec:applications} we apply these results to the fixed points of coupled minimal models, and we conclude in Section~\ref{sec:conclusions}.

    \section{Pedestrian review of $\mathcal{W}$-algebras}\label{sec:review}
    In this section we review the basics of chiral algebras in very elementary terms. We give our practical definition, review some basic examples and quickly recall some methods to construct them. We then focus our attention on the constructive algebraic approach using the Jacobi identities for the cylinder Fourier modes of the conserved currents. We review the basic formulas, the counting of quasi-primaries, the construction of Virasoro block coefficients and of the relevant polynomials of the Fourier mode numbers. 
\subsection{Basics of Chiral algebras}
Every local 2d CFT comes equipped with a holomorphic/chiral stress tensor
\begin{equation}
    \bar{\partial}T(z)=0\,,
\end{equation}
with quantum numbers $h=(\Delta+\ell)/2=2$ and $\bar{h}=(\Delta-\ell)/2=0$.\footnote{Of course, a anti-holomorphic component with $h=0$ and $\bar{h}=2$ also exists. The same is true for the additional conserved currents for parity preserving CFTs. Throughout the paper we will focus, without loss of generality, only on the holomorphic sector.} The cylinder Fourier modes/plane Laurent modes
\begin{equation}
    L_n = \oint \frac{dz}{2\pi i} z^{n+1}T(z)\,,\quad T(z)=\sum_n \frac{L_{n}}{z^{n+2}}\,,
\end{equation}
obey the Virasoro algebra ($\mathcal{V}$) with central charge $c$
\begin{equation}
    [L_m,L_n]=(m-n)L_{m+n}+\frac{c}{12}m(m^2-1)\delta_{m+n,0}\,,
\end{equation}
which is fixed by the holomorphic OPE of the stress-tensor 
\begin{equation}
    T(z)T(0)=\frac{c}{2z^4}+\frac{2T(0)}{z^2}
    +\frac{\partial T(0)}{z}+\mathcal{O}(1)\,,
\end{equation}
via a famous contour deformation argument~\cite{Ginsparg}. In the presence of additional conserved currents $W$ of spin $h$
\begin{equation}
    \bar{\partial}W(z)=0\,,
\end{equation}
we can once again introduce its Fourier modes
\begin{equation}
    W_n=\oint\frac{dz}{2\pi i}\,z^{n+h-1}W(z)\,,\quad
    W(z)=\sum_n\frac{W_n}{z^{n+h}}\,,
\end{equation}
whose algebra of commutators together with the stress-tensor form the chiral algebra ($\mathcal{A}$) of the CFT. This is once again equivalent to the OPE of the holomorphic operators. The additional currents are Virasoro primaries, which in terms of the Fourier modes means that
\begin{equation}
    [L_m,W_n]=\big((h-1)m-n\big)W_{m+n}\,, \label{eq:VirarosoPriDef}
\end{equation}
for all $m$. When this commutator only holds for the global conformal generators $L_0$ and $L_{\pm1}$, the operator is instead called a quasi-primary, i.e. it is a primary of the global conformal algebra only. This is the case of the stress-tensor itself, which fails to be a Virasoro primary due to the central term. We normalize the currents in the same way as the stress-tensor, such that their two-point function is
\begin{equation}
\label{Wnormalization}
    \langle W(z)W(0)\rangle=\frac{c}{h}\,\frac{1}{z^{2h}}\,.
\end{equation}

\medskip

 When the additional conserved currents have spin $h=1$ the chiral algebra is called a current or Kac-Moody algebra \cite{KnizhnikZamolodchikov:1984} and when $h=3/2$ it is called a super-algebra \cite{FriedanQiuShenker1985}. Instead, we will focus on bosonic currents ($h\in\mathbb{Z}$) with $h\geq3$, i.e. higher-spin currents. Such chiral algebras are usually referred to as $\mathcal{W}$-algebras, due to the choice of nomenclature for the spin-3 current that Zamolodchikov introduced in \cite{Zamolodchikov_W}.
Let us then review this so-called $\mathcal{W}_3$ algebra \cite{Zamolodchikov_W}, generated by the stress-tensor $T$ and a single spin-3 current $W$. A more general notation is to write $\mathcal{W}_3=\mathcal{W}(2,3)$ which enumerates the spin of the conserved currents which generate the algebra. The singular part of the OPE of these currents is given by
\begin{equation}
\begin{aligned}
    T(z)W(0)&\sim\frac{3W(0)}{z^2}+\frac{\partial W(0)}{z}\,,
   \\
    W(z)W(0)&\sim\frac{c}{3z^6}+\frac{2T(0)}{z^4}+\frac{\partial T(0)}{z^3}\\
    &\quad+\frac{1}{z^2}\left(\frac{32}{5c+22}\Lambda
        +\frac{3}{10}\partial^2T\right)(0)
        +\frac{1}{z}\left(\frac{16}{5c+22}\partial\Lambda
        +\frac{1}{15}\partial^3T\right)(0)\,,\\
    \Lambda&=:\!TT\!:-\frac{3}{10}\partial^2T\,,
\end{aligned}
\end{equation}
and when writing the algebra in terms of Fourier modes we have
\begin{equation}
\begin{aligned}
    [L_m,W_n]&=(2m-n)W_{m+n}\,,\\
    [W_m,W_n]&=\frac{c}{360}m(m^2-1)(m^2-4)\delta_{m+n,0}\\
    &\quad+\frac{m-n}{30}(2m^2+2n^2-mn-8)L_{m+n}
        +\frac{16(m-n)}{5c+22}\Lambda_{m+n}\,,
\end{aligned}
\end{equation}
The first line simply says that $W$ is a Virasoro primary of spin 3,  \eqref{eq:VirarosoPriDef}, while the second line involves products of modes of the stress-tensor, including the spin-4 quasi primary $\Lambda$. This immediately highlights a key complication of $\mathcal{W}-$algebras: they are non-linear structures. It is also apparent that the non-linearity emerges from the contribution to the OPE of Virasoro descendents of the identity which are quasi-primary: these are composite operators built out of normal ordered products of the \textit{strong generators} or \textit{simple fields} $T(z),W(z)$ and their derivatives.

More generally, composite operators built of $W$ which are Virasoro primaries can also appear in the OPE. For example, the $\mathcal{W}_4=\mathcal{W}(2,3,4)$ algebra with generators $T,W,U$ obeys \cite{KauschJacobi,Blumenhagen_paper}
\begin{equation}
\begin{gathered}
    \begin{aligned}
        W\times W&=\frac{c}{3}[\mathbf{1}]+\gamma[U]\,,\\
        W\times U&=\frac{3\gamma}{4}[W]\,,\\
        U\times U&=\frac{c}{4}[\mathbf{1}]+C_{44}^{4}[U]+C_{44}^{P}[P_6]\,,
    \end{aligned}
\end{gathered}
\end{equation}
where we used $[\mathcal{O}]$ to denote the Virasoro family of $\mathcal{O}$ and $P_6$ is the primary projection of the normal ordered product $:\!WW\!:$. This algebra already exhibits most of the complications that occur in a generic $\mathcal{W}$-algebra. 

\paragraph{Methods of construction of $\mathcal{W}$-algebras}
The constructions of $\mathcal{W}-$algebras can roughly be divided into high-brow (mathematical) and low-brow (bootstrap) approaches~\cite{Bouwknegt_W_big,Bilal:1991eu}.

In the mathematical physics side, Bais, Bouwknegt, Schoutens, and Surridge \cite{BBSS_casimir} observed that
a two-dimensional theory whose conserved currents themselves close into an
infinite-dimensional algebra --- an affine, or Kac--Moody, algebra built on a
simple Lie algebra $\mathfrak{g}$ --- contains, besides the stress tensor, a
family of higher-spin chiral currents constructed from the invariant polynomials
of $\mathfrak{g}$. Each such \emph{Casimir invariant} supplies one generator,
whose spin is the degree of that polynomial, and the algebra they close into is
called a \emph{Casimir algebra}. A companion construction \cite{BBSS_coset}
obtains extended algebras instead as the symmetry that survives when one theory
is divided by a subtheory, in the spirit of the coset models of Goddard, Kent,
and Olive \cite{GKO}; the precise relation between the two was worked out over
the following years \cite{Unifying_coset}.

In parallel, and largely independently, $\mathcal{W}$-algebras became an object
of study in pure mathematics. The decisive step was taken by Feigin and Frenkel
\cite{Feigin_Frenkel}, who showed that these algebras all arise from a single
uniform construction, called the quantized Drinfeld--Sokolov reduction~\cite{DrinfeldSokolov}, which turns an
affine Kac--Moody algebra into a $\mathcal{W}$-algebra. The development of a uniform framework turned questions that could previously be
settled one example at a time into structural ones, which are correspondingly
harder. For instance, it had long been expected on CFT grounds that the
$\mathcal{W}$-algebra analogues of the Virasoro minimal models carry only
finitely many irreducible representations, but this was rigorously established only two
decades later, by Arakawa \cite{Arakawa2007,Arakawa2015}. This line of work has since grown into a field in its own right as the theory of Vertex Operator Algebras (VOAs).\footnote{For an entry
point on this literature see \cite{Arakawa2017}.} We shall not attempt to make justice to this large body of work.\footnote{Another parallel subfield where $\mathcal{W}$-algebras figure prominently are chiral algebra sectors of higher-dimensional SCFTs. See, for example \cite{Beem2015,BRvR2015,BonettiMeneghelliRastelli2019,GaberdielLi2025,BonettiMeneghelli2026,Woolley2025} for a sampling of results.}

\medskip

The bootstrap approach instead attempts to construct the algebras by fixing
their generator content and imposing consistency conditions. For example,
let $W$ be the lightest Virasoro primary generator, of spin $s$, normalized
to have unit two-point function. Its four-point function must satisfy
\begin{equation}
    \langle W(z_1)W(z_2)W(z_3)W(z_4)\rangle
    = \frac{\mathcal{G}(z)}{z_{12}^{2s}z_{34}^{2s}}
    = \frac{\mathcal{G}(1-z)}{z_{14}^{2s}z_{23}^{2s}},
    \qquad
    z=\frac{z_{12}z_{34}}{z_{13}z_{24}},
\end{equation}
with $z_{ij}=z_i-z_j$. This is just the crossing equation. Using the OPE,
the four-point function can then be written as a sum of Virasoro blocks,
\begin{equation}
    \mathcal{G}(z)
    = \sum_{\mathcal{O}}
      C_{WW\mathcal{O}}^2\,\mathcal{F}_{h_{\mathcal{O}}}(z),
    \qquad
    \mathcal{F}_h(z)=z^h\bigl(1+O(z)\bigr),
\end{equation}
where the sum runs over an orthonormal basis of Virasoro primaries in the
$W\times W$ OPE, including the identity. The blocks also depend on $c$ and
on the external weight $s$.

The conformal Ward identities fix the prefactor above, and locality of the
chiral fields implies that the correlator is meromorphic, with poles only
at coincident insertions. In the frame $(\infty,1,z,0)$ it has poles of
order at most $2s$ at $z=0,1$ and is bounded as $z\to\infty$. Thus, even
though the sum over Virasoro blocks can be infinite, the correlator itself
belongs to a finite-dimensional space \cite{Zamolodchikov_W,Headrick:2015gba},
\begin{equation}
    \langle W(\infty)W(1)W(z)W(0)\rangle
    = z^{-2s}\mathcal{G}(z)
    = A_0+\sum_{p=1}^{2s}
      \left(\frac{A_p}{z^p}+\frac{B_p}{(1-z)^p}\right).
\end{equation}

The matching of the two conformal block decompositions expresses
associativity of the OPE in this four-point function. In terms of the
Fourier modes $W^a(z)=\sum_{m\in\mathbb{Z}}W^a_m z^{-m-s_a}$, the same
consistency condition takes the form of matrix elements of the Jacobi
identity,
\begin{equation}
    [W^a_m,[W^b_n,W^c_p]]
    +[W^b_n,[W^c_p,W^a_m]]
    +[W^c_p,[W^a_m,W^b_n]]=0.
\end{equation}
The finite-dimensional basis for the four-point function is mirrored, in the corresponding matrix elements of the Jacobi identity, by a finite basis of polynomials in the Fourier mode numbers.
In the remainder of this section we will review in great detail the key ingredients needed to implement the algebraic/Jacobi approach in practice.

 \subsection{Bootstrap via Jacobi identities}
     We consider a general bosonic $\mathcal{W}(2, \{\Delta_i\})$ algebra, where $\Delta_i \equiv (\delta_1,...,\delta_n)\subset \mathbb{N}$ are the spins of the primary \textit{strong} generators (or simple fields)\footnote{As usual, strong generators are defined as the minimal set of operators that generate the full set of holomorphic operators by repeated normal-ordered products with themselves and their derivatives. This is different from a set of operators which generate the algebra under repeated OPEs.} $W^1, ..., W^n$ of the algebra. The starting point of the mode-algebra approach to the study of $\mathcal{W}$-algebras is the general commutation relation between two quasi-primary holomorphic fields which can be expressed as a finite sum of quasi-primary fields on the right-hand side. Letting $\mathcal{Q}^k$ be the set of linearly independent quasi-primary fields with dimension $\delta_k$, we can write this commutator as
\begin{equation}
    \left[ W^i_m, W^j_n \right] = \sum_{N=2}^{\delta_i+\delta_j -1}\sum_{\phi \in \mathcal{Q}^N} C_{ij}^\phi p_{\delta_i \delta_j N}(m,n)\phi_{m+n} + \text{constant}\,.\label{eq:CommutatorW}
\end{equation}
In general, composite quasi-primary fields will appear on the right-hand side of the commutators, not just the strong generators $W^i$ themselves. The polynomials are given by
\begin{equation}
    p_{ijk}(m, n) = \sum_{\substack{r,s \in \mathbb{Z}_0^+ \\ r+s=h_i+h_j-h_k-1}} C_{r,s}^{ijk} \cdot \binom{-m + h_i - 1}{r} \cdot \binom{-n + h_j - 1}{s}\,,
    \label{polinomial}
\end{equation}
where the constants $C_{r,s}^{ijk}$ are 
\begin{equation}
    C_{r,s}^{ijk} = (-1)^r \frac{(2h_k - 1)!}{(h_i + h_j + h_k - 2)!} \prod_{t=0}^{s-1} (2h_i - 2 - r - t) \prod_{u=0}^{r-1} (2h_j - 2 - s - u)\,.
\end{equation}
These polynomials are fixed by the global $\mathfrak{sl}(2)$ symmetry~\cite{Bowcock_QP}. They resum the contributions of all the derivatives of $\phi$, which is why only quasi-primary fields appear on the right-hand side. The sum over $N$ in (\ref{eq:CommutatorW}) stops at $\delta_i+\delta_j-1$ because only the singular part of the OPE contributes to the commutator, and the constant is the central term, proportional to the two-point function of $W^i$ and $W^j$. Exchanging the two fields in the commutator gives, for $\phi$ of dimension $N$,
\begin{equation}
    C_{ji}^{\phi}=(-1)^{\delta_i+\delta_j+N}\,C_{ij}^{\phi}\,.
    \label{parity_C}
\end{equation}
In particular, two identical fields only exchange quasi-primaries of even dimension, and $C_{WW}^{W}=0$ when the spin of $W$ is odd. These are consequences of parity invariance that we will use repeatedly throughout the text.

The Jacobi identities will follow from evaluating 
\begin{align}
    \left [ W_q^l,\left[ W^i_m, W^j_n \right] \right ]  = \sum_{N}^{\delta_i+\delta_j -1}\sum_{\phi \in \mathcal{Q}^N} C_{ij}^\phi p_{\delta_i \delta_j N }(m,n) [W_q^l, \phi_{m+n}]\,,
\end{align}
which can be done by using once again the general form of the commutator. We now obtain
\begin{align}
    [W_q^l, \phi^k_{m+n}] = \sum_{M}^{\delta_l+N-1}\sum_{\phi'\in \mathcal{Q}^{M}} C_{q \phi}^{\phi'} p_{\delta_q N M }(q,m+n) \phi'_{m+n+q} + \text{constant}\,,
\end{align}
allowing us to write 
\begin{equation}
    \left [ W_q^l,\left[ W^i_m, W^j_n \right] \right ]  = \sum_{N=2}^{\delta_i + \delta_j -1 } \sum_{M=2}^{\delta_q + N -1 } \sum_{\phi, \phi' \in \mathcal{Q}^N, \mathcal{Q}^M} C_{ij}^{\phi}C_{q\phi}^{\phi'} p_{\delta_i \delta_j N}(m,n) p _{\delta_q NM}(q, m+n) \phi ' _{m+n+q}\,.
\end{equation}
Fixing the $\phi'$ field to be a simple field $W^l$, we can write the $(ijk|l)$ Jacobi identity as 
\begin{equation}
\label{jacobiQP}
    \sum_{N=0}^{\delta_i + \delta_j -1 } \sum_{\phi \in \mathcal{Q}^N} C_{ij}^{\phi}C_{q\phi}^{l} p_{\delta_i \delta_j N}(m,n) p _{\delta_q N \delta_l}(q, m+n) + \text{cyclic} = 0\,.
\end{equation}
While equation \eqref{jacobiQP} is correct, it does not use Virasoro symmetry to relate the OPE coefficients of different quasi-primaries in terms of the Virasoro primary. To do so, we write 
\begin{equation}
    \sum_{q \in \mathcal{Q}^N} C_{ij}^{\phi}C_{q\phi}^{l} = d^{ll}\sum _{\phi, \phi' \in \mathcal{Q}^N} C_{ij\phi}D^{\phi\phi'}C_{lq\phi'},
\end{equation}
where $d^{ll}$ corresponds to the norm of the $W^l$ field, given by $c/\delta_l$, and $D^{\phi \phi'}$ is the inverse norm matrix of the quasi-primary fields at level $N$.
Then, introducing the $\beta$ coefficients which relate the three-point functions of quasi-primaries to the three-point functions of the respective Virasoro primaries, we can write
\begin{equation}
    \sum_{q \in \mathcal{Q}^N} C_{ij}^{\phi}C_{q\phi}^{l} = d^{ll} C_{ijp} C_{lq p}\sum _{\phi, \phi' \in \mathcal{Q}^N} \beta_{ij}^{p, \{ \phi\}}D^{\phi\phi'}\beta_{lq}^{p, \{ \phi'\}}\,.
\end{equation}
Defining the resulting coefficient 
\begin{equation}
\chi_{\delta_i,\delta_j}^{\delta_l, \delta_q}\left (\delta_p | N \right ) \equiv \sum _{\phi, \phi' \in \mathcal{Q}^N} \beta_{ij}^{p, \{ \phi\}}D^{\phi\phi'}\beta_{lq}^{p, \{ \phi'\}}\,,
\label{coeficient}
\end{equation}
and the polynomial 
\begin{equation}
    P_{\delta_i \delta_j}^{\delta_q \delta_l}(N| m,n, q) \equiv p_{\delta_i \delta_j N}(m,n) p _{\delta_q N \delta_l}(q, m+n)\,,
    \label{polinomial_product}
\end{equation}
we can write the Jacobi identity $(ijq|l)$ explicitly as
\begin{equation}
    \sum_{N=2}^{\delta_i + \delta_j -1 } \sum_{p, p' \in \mathcal{P}^N} \left ( C_{ij}^{p} D_{p, p'} C_{lq}^{p'} \right ) \chi_{\delta_i,\delta_j}^{\delta_l, \delta_q}\left (\delta_p | N-\delta_p \right ) P_{\delta_i \delta_j}^{\delta_q \delta_l}(N| m,n, q) + \text{cyclic} = 0\,.
    \label{general_jacobi}
\end{equation}
This equation has three key ingredients. The first of these are the structure constants of the Virasoro primaries. These are the unknowns and to solve the set of Jacobi identities means to fix these OPE coefficients, and potentially the central charge $c$. The second ingredient are the coefficients $\chi$, which contain the information about Virasoro representation theory. These are functions of the central charge and of the conformal dimensions of both the generators considered in the identity and of the exchanged primaries. These objects are closely connected to Virasoro blocks and become harder to compute as $N$ increases. The third part are the polynomials $P$ of the mode numbers $(m,n,q)$, which are universally known and determined by global conformal symmetry. The number of linearly independent polynomials that appear on a given identity fix the number of restrictions associated with a given identity. Generally, it is the interplay between the number of unknowns associated with Virasoro primary structure constants and the number of restrictions fixed by the polynomials that determine whether a given algebra is exceptional or generic.

To solve the full set of Jacobi identities is generally a very hard problem. As we increase the number of generators, the set of equations grow and become interconnected non-linearly via the products of OPE coefficients, becoming a structurally difficult problem to explicitly solve. On the other hand, as the spin of the generators increases, the coefficients $\chi$ become complicated rational functions of the central charge making the problem computationally intensive. In what follows, we review the technical tools to address each one of the necessary ingredients.

\subsection{Virasoro primary spectrum}

For identities only involving the lowest spin generators, the only primaries that can appear in intermediate channels are the strong generators themselves. In particular, for $\mathcal{W}$ algebras with only two generators, this is the only type of identity one must consider. However, for more general identities involving heavier operators, composite Virasoro primaries appear. While the explicit form of the fields is in general hard to obtain,\footnote{A very systematic implementation was introduced in the famous \texttt{Mathematica} packages \cite{Thielemans_mathematica,Thielemans_mathematica1}} in the Jacobi identity approach this is not a limitation as we only need to know how many such operators exist. Below, we review how to count them.

Many of the exchanged Virasoro primaries are $\mathcal{W}$-descendants and it is therefore useful to decompose the modules of a $\mathcal{W}$-algebra into a direct sum of Virasoro representations:
\begin{equation}
    H^W = \bigoplus_{h} H_h ^\text{vir},
    \label{decomposition}
\end{equation}

We can write the generating function $F(q)$ for the number of states in the vacuum Verma module of a freely generated $\mathcal{W}$-algebra:
\begin{equation}
\label{genfunccharact}
    F(q) = \prod_{n\geq2} \frac{1}{1-q^n}\prod_{i=1}^r  \prod_{n\geq\delta_i} \frac{1}{1-q^n} = \prod_{n\geq2} \frac{1}{1-q^n}G(q; \{\delta_i\}) ,
\end{equation}
where we defined the function
\begin{equation}
    G(q; \{ \delta_i\} ) = \prod_{i=1}^r  \prod_{n\geq\delta_i} \frac{1}{1-q^n} = \prod_{i=1}^r \frac{1}{(q^{\delta_i}; q)_{\infty}},
\end{equation}
where $(a; q)_\infty$ is the infinite extension of the so-called $q$-Pochhammer symbol.\footnote{This symbol is defined as \cite{Weisstein_qPochhammer}
\begin{equation}
    (a;q)_\infty = \prod_{k=0}^\infty(1-aq^k).
\end{equation}}
While this counting formula does not apply to non-freely generated algebras, this is not a problem for us: since we are mostly interested in counting the number of unfixed OPE coefficients, using the counting for the freely generated case can only overestimate the number of unknowns, and our conclusions will therefore apply to a generic algebra. 
The decomposition \eqref{decomposition} allows us in particular to decompose the vacuum character of a $\mathcal{W}$-algebra into Virasoro characters. We have
\begin{equation}
\label{Genfunc}
    F(q)=\chi_0 G(q) = \chi_0 + \sum_{h>0} P(h)\chi_h , \hspace{0.7cm}  \chi_0= \prod_{n\geq2} \frac{1}{1-q^n},
\end{equation}
where $P(h)$ is the number of Virasoro primaries with dimension $h$.
By expanding both sides of the equation in $q$ and matching coefficients, we obtain the number of Virasoro primaries for a given dimension. Explicitly, writing the Taylor expansion of $G(q;\{\delta_i\})$ as
\begin{equation}
    G(q;\{\delta_i\}) = \sum_{n\geq0} g_n\, q^n, \qquad g_0=1,
\end{equation}
substituting this expansion into \eqref{Genfunc}, and matching powers of $q$ term by term gives
\begin{equation}
    P(1) = g_1, \qquad P(h) = g_h - g_{h-1} \quad (h\geq2),
    \label{Pexplicit}
\end{equation}
making the counting completely algorithmic. The study of the multiplet case made clear that the number of unknowns for a given Jacobi identity is not necessarily related to the number of primaries, but to the number of primaries with different dimensions. Therefore, it is useful to define the following counting functions:
\begin{align}
    n(\delta_{\text{min}},\delta_{\text{max}})
    \equiv
    \sum_{\substack{h=\delta_{\text{min}} \\ h\in \mathbb{N}}}^{\delta_{\text{max}}}
    \Theta\bigl(P(h)-1\bigr),
    \label{count2}\\
    n_e(\delta_{\text{min}},\delta_{\text{max}})
    \equiv
    \sum_{\substack{h=\delta_{\text{min}} \\ h\in 2\mathbb{N}}}^{\delta_{\text{max}}}
    \Theta\bigl(P(h)-1\bigr),
    \label{count1}
\end{align}
where $\Theta$ is the standard Heaviside function, which makes the counting blind to degeneracies.

\subsection{Virasoro block coefficients $\chi$}
\label{coefficients}
In this section, we provide an algorithm to compute the Virasoro representation-theoretic coefficients $\chi$ that appear in the Jacobi identities. These are highly non-trivial objects, which are fixed by four-point Virasoro blocks which are notoriously computationally intensive to compute. Therefore, a main difficulty in explicit constructions of $\mathcal{W}$-algebras with high-spin generators is not even to solve the system of Jacobi identities: it is to first formulate it.

\paragraph{Explicit construction}

The first step in computing the coefficients is to find a basis of the quasi-primaries. It is convenient to treat separately the cases of quasi-primaries in the vacuum module and those which are descendents of a non-trivial Virasoro primary.  

In general, a quasi-primary $\phi_i$ in the family of the identity is a superposition of descendants of the vacuum. Since the vacuum is invariant under the global conformal group, only descendants involving no $L_{-1}$ modes are relevant. At level $N$, the Verma module has $p(N)$ descendants. Let $V_o^N$ be the subspace of the Verma module at level $N$ with no $L_{-1}$ modes. The number of partitions of $N$ not involving $1$ is $p(N)-p(N-1)$, and therefore $\dim V_o^N = p(N)- p(N-1)$. Note that for the first level $N=2$ the space $V_o^1$ is empty. 

The quasi-primaries $\phi_i$ at level $N$ span the vector space $\mathcal{Q}^{N}$, which is such that
\begin{equation}
    V_o^N = \mathcal{Q}^{N} \oplus L_1 V_o^{N-1},
\end{equation}
such that $\dim \mathcal{Q}^{N} = \dim  V_o^N - \dim  V_o^{N-1} = p(N)- 2p(N-1) + p(N-2)$, as written for example in \cite{Blumenhagen_paper}. Let now $L_{1}^{N}$ be the linear map $L_{1}^{(N)}: V_o^N \rightarrow V_o^{N-1}$. Its matrix representation is $(\mathcal{L}_{1}^{(N)})_{mn} \equiv \langle L_{\boldsymbol{n}}| L_1 |L_{\boldsymbol{m}}  \rangle $ where $L_{\boldsymbol{n}}|0\rangle \in V_o^{N-1}$ and $L_{\boldsymbol{m}}|0\rangle \in V_o^{N}$. The space of quasi-primaries is then, by definition, the null space of $L_1$:
\begin{equation}
    \mathcal{Q}_o^{N}  = \ker \mathcal{L}_1^{N}.
\end{equation}

Let then the full set of $p(N)$ descendants be $\{|\boldsymbol{n}_1 \rangle, ..., |\boldsymbol{n}_{P(N)}\rangle \}$. Then, the quasi-primaries $\phi_i$ are given by 
\begin{equation}
    \phi_i = (\mathcal{Q_o}^{N})_{ij} | \boldsymbol{n}_i \rangle,  \hspace{0.5cm} i = 1, ..., \dim \mathcal{Q}^{N}.
    \label{quasi-primaries}
\end{equation}

Having computed the overall norm matrix, we only need to compute the $\beta$ coefficients $\beta_{WW}^{I, \{ \phi\}}$, which are simply given by
\begin{equation}
    \langle \phi^{(1)}_{-\delta } \phi^{(2)}_{N-\delta } \phi_N\rangle = \frac{c}{\delta}\beta_{h_1 h_2}^{0, \{ \phi\}}.
\end{equation}
These $\beta$ coefficients are also implemented in a public \texttt{Mathematica} notebook by Headrick \cite{HeadrickVirasoro}. 

We can organize all the $\beta$ coefficients associated with the quasi-primaries into a vector,
\begin{equation}
    \boldsymbol\beta_{h_1 h_2}^{0, \{ N\}} = (\beta_{h_1 h_2}^{I, \{ \phi_i\}}),  \hspace{0.5cm} i = 1, ..., \dim \mathcal{Q}^{N},
\end{equation}
and finally write
\begin{equation}
    \frac{c}{\delta}  \chi_{\delta_1,\delta_2}^{\delta_3, \delta_4}\left (0| N \right ) = \frac{\delta}{c} \left ({\boldsymbol\beta_{h_1 h_2}^{0, \{ N\}}}\right )^\dagger \left (D^N\right )^{-1}  \left ( {\boldsymbol\beta_{h_3 h_4}^{0, \{ N\}}} \right ).
    \label{coef0}
\end{equation}
To see an explicit example, let us consider the equal weight case $\delta_1=\delta_2=\delta_3 = \delta_4 = \delta$. We obtain the following expressions for the three lowest levels at arbitrary $c$:
\begin{align}
    \frac{c}{\delta}  \chi_{\delta,\delta}^{\delta, \delta}\left (0| 2 \right ) 
    &= 2\delta, \label{coef1} \\
    \frac{c}{\delta}  \chi_{\delta,\delta}^{\delta, \delta}\left (0| 4 \right ) 
    &= \frac{2 \delta  (5 \delta +1)^2}{5 (5 c+22)}, \\
    \frac{c}{\delta}  \chi_{\delta,\delta}^{\delta, \delta}\left (0| 6 \right ) 
    &= \frac{\delta}{63 (2 c-1) (5 c+22) (7 c+68)}\Big(
    196 c^2 \delta ^2+28 c^2 \delta +c^2+5880 c \delta ^4 \nonumber\\
    &\qquad{}+7056 c \delta^3+6048 c \delta ^2+1176 c \delta +90 c+2436 \delta ^4\nonumber\\
    &\qquad{}
    -9576 \delta ^3-1036 \delta ^2-784 \delta -40\Big).
    \label{coef2}
\end{align}
The expressions rapidly get more involved as the level increases, due to the exponentially growing size of the Gram matrix. Note that in order to construct the Jacobi identities for a given $\mathcal{W}(2, \delta)$ we need to compute these expressions up to level $N=2\delta-2$. We also note that, in order to treat the case of $\mathcal{W}$-algebras  of the form $\mathcal{W}(2, 2\delta+1)$, these are the only coefficients that we need to consider.

For the case of the conformal family of a strong generator of spin $\delta$, the logic is similar, except for the fact that the $L_{-1}$ modes do not annihilate the state $|W\rangle$, and therefore we must consider the full Verma module at level $N$, $M(\delta|N)$. Similarly, the quasi-primaries at level $N$ of the $W$ conformal family span the vector space $\mathcal{Q}_{\delta}^N$, which is such that
\begin{equation}
    V_\delta^N = \mathcal{Q}_\delta^{N} \oplus L_1 V_\delta^{N-1},
\end{equation}
with $\dim  \mathcal{Q}_\delta^{N} = p(N)- p(N-1)$. Paralleling the case of the identity, the norm matrix of the quasi-primaries of $W$ at level $N$, $D_{\delta}^N$, can be written as $D_\delta^N= \mathcal{Q}_\delta^N  \mathcal{G_\delta}^N (\mathcal{Q}_\delta^N)^\dagger$. The $\beta$ coefficients can be computed in the same way as before and
organized into vectors $\boldsymbol{\beta}_{h_1h_2}^{\delta,\{N\}}$, with
components $\beta_{h_1h_2}^{\delta,\{\phi_a\}}$ for the level-$N$
quasi-primaries $\phi_a$ in the $W$ family. In the normalization where
the Virasoro block has unit leading coefficient, we obtain
\begin{equation}
\label{chigeneral}
    \chi_{h_1,h_2}^{h_3,h_4}\left(\delta\mid N\right)
    =
    \langle W|W\rangle\,
    \left(\boldsymbol{\beta}_{h_1h_2}^{\delta,\{N\}}\right)^{\mathsf T}
    \left(D_\delta^N\right)^{-1}
    \boldsymbol{\beta}_{h_3h_4}^{\delta,\{N\}}\,.
\end{equation}
These computations are very similar to the ones carried out to
explicitly obtain Virasoro conformal blocks~\cite{block2025}. Indeed, the coefficients are related to the Virasoro conformal blocks projected on the quasi-primary subspace. 

\paragraph{Recursion relation and conformal block decomposition}

We will now explain how the $\chi$ coefficients are related to the Virasoro conformal blocks. Intuitively, the $\chi$s reorganize the Virasoro block by
quasi-primary rather than by all scaling operators. We will make this precise below,
closely following \cite{Perlmutter:2015iya}.

Using the shorthand $h_i = \{h_1, h_2, h_3, h_4 \}$, we denote by $\mathcal{F}(c, h_i, h_p,z)$ the Virasoro conformal block for the four-point function on the sphere. This block admits a series expansion around $z=0$: 
\begin{equation}
    \mathcal{F}(c, h_i, h_p,z) = z^{h_p}\sum_{k=0}^{\infty}  \mathcal{F}_k(c, h_i, h_p,z)z^k.
\end{equation}

However, we can also exploit the $SL(2, \mathbb{R})\times SL(2, \mathbb{R})$ global conformal subalgebra grouping terms into global conformal families built on quasi-primaries. This $SL(2, \mathbb{R})$ decomposition induces a branching of the Virasoro block into global blocks, which are just the usual hypergeometric functions:
\begin{equation}
    \mathcal{F}(c, h_i, h_p,z) = \sum_{q} \frac{C_{12q}' C_{34q}'}{\mathcal{N_q}} z^{h_p} {}_2F_1(h_q+ h_{12}, h_q+ h_{34}, 2h_q; z). 
    \label{global decomposition}
\end{equation}
The sum is over all the quasi-primaries $O_q$ in the Verma module $M(c, h_p)$ and $\mathcal{N_q} = \langle O_q| O_q \rangle $ is the Zamolodchikov metric. The expansion coefficients $C_{12q}'$ and $C_{34q}'$ are simply the OPE coefficients of $O_q$ normalized by those of $O_p$:
\begin{equation}
    C_{12q}' = C_{12q}/C_{12p}.
\end{equation}
The sum \eqref{global decomposition} can be organized into levels. The quasi-primaries in the Verma module $M(c, h_p)$ have dimensions $h_q= h_p+q$, so we can write the global block decomposition as
\begin{equation}
\mathcal{F}(c,h_i,h_p,z)=z^{h_p}
\sum_{q=0}^{\infty}
\chi_q(c,h_i,h_p)\,
z^{q}\,
{}_2F_1\left(
h_p+q+h_{12},
h_p+q+h_{34};
2(h_p+q);
z
\right),
\end{equation}
where 
\begin{equation}
\chi_q(c,h_i,h_p)
=
\sum_{O_q\in M(c,h_p)}
\frac{C'_{12q}C'_{34q}}{\mathcal{N}_q}.
\end{equation}
The crucial observation is that this object is precisely the coefficient that appeared and was computed in the previous sections:
\begin{equation}
    \chi_q(c,h_i,h_p) = \chi_{h_1, h_2}^{h_3, h_4}(q|h_p).
\end{equation}
This makes the equivalence between imposing crossing symmetry on the four-point functions and imposing the Jacobi identities on the modes of those same fields manifest. In both approaches, the Virasoro conformal block is the central object in imposing the associativity of the algebra.

This construction offers an alternative way to compute the coefficients $\chi_q(c,h_i,h_p)$. In \cite{Perlmutter:2015iya}, a closed-form expansion for the four-point Virasoro blocks on the sphere for arbitrary operator dimensions and central charge $c$ was developed, precisely by solving the Zamolodchikov recursive relation~\cite{Zamolodchikov:1984recurrence} in order to compute these coefficients. By implementing this recursive construction in \texttt{Mathematica}, this method avoids an explicit construction of the Gram matrix and therefore allows computations at higher levels $N$ (and therefore higher values of $\delta$) in feasible time. As we shall see in the next section, this will allow us to extend the known results in the literature to much higher values of $\delta$.\footnote{ Recently, the authors of \cite{Poland2026VirasoroBlocks,KousvosPiazzaVichi2026} further streamlined the calculation of Virasoro blocks. It would be interesting to use their approach to push our calculations even further.}

\paragraph{Large-$c$ limit}
\label{sec_largeC}

For the purposes on determining when a given $\mathcal{W}$ algebra is exceptional or generic, we do not need to explicitly solve the Jacobi identities, but instead only to try to understand when the system has enough restrictions to fix the structure constants. For that purpose, it turns out that more important than explicitly computing the $\chi$ coefficients is finding their large $c$-limit.
In order to establish that a given $\mathcal{W}$-algebra is exceptional, it suffices to exhibit a
single value of the central charge at which the Jacobi identities fail, and
$c \to \infty$ is a very tractable value to do this analysis, since most Virasoro descendants are suppressed.\footnote{
Strictly speaking, a generic $\mathcal{W}$-algebra may still fail to exist at
isolated values of $c$. For instance, $\mathcal{W}(2,3)$ does not exist at
$c=-22/5$, where the composite field $\Lambda$ becomes null. Similarly, for the
generic algebras $\mathcal{W}(2,4)$ and $\mathcal{W}(2,6)$, the squared
structure constant $(C_{WW}^{W})^2$ that enters the Jacobi identities is a
rational function of the central charge, with poles at finite values of $c$
where the algebra is not well defined. The failure of the Jacobi identities at
a single finite value of $c$ is therefore not enough to conclude that an
algebra is not generic. In the limit $c\to\infty$, by contrast, the exchanged
Virasoro families contain no null states. Hence, if the Jacobi identities
cannot be satisfied in this limit the algebra cannot be
generic: it can exist at most at isolated values of $c$.}
The study of this limit in determining the class of generic $\mathcal{W}$-algebras was carried out before in the context of the so called vacuum-preserving algebras in \cite{BowcockWatts_classification} and in the context of conformal bootstrap of the 4-pt functions \cite{Verstegen:1995yu}. 

The explicit expressions of Eqs.~\eqref{coef1}--\eqref{coef2} and \eqref{chigeneral}  allow us to conclude 
\begin{align}
    &\lim_{c\rightarrow\infty}\frac{c}{\delta}\,\chi_{\delta,\delta}^{\delta,\delta}(0|2) = 2\delta, \\
    &\lim_{c\rightarrow\infty}\frac{c}{\delta}\,\chi_{\delta,\delta}^{\delta,\delta}(0|N>2)
      =\lim_{c\rightarrow\infty}\chi_{\delta,\delta}^{\delta,\delta}(\delta|N\geq2) = 0\,.
\end{align}
The reason can be read off from the structure of $\chi$ itself. By
Eq.~\eqref{coeficient}, $\chi$ is a contraction of two vectors of $\beta$
coefficients with the inverse of the Gram matrix restricted to the quasi-primary
subspace. The $\beta$ coefficients are independent of $c$, so the whole
$c$-dependence sits in $(D^N)^{-1}$, and the large $c$ limit is controlled by the
lowest power of $c$ occurring in the norm of a quasi-primary at level $N$, implying that the inversion turns the heaviest states into the smallest contributions.

The norm of a state $L_{-n_1}\cdots L_{-n_k}\lvert 0 \rangle$ is a polynomial in
$c$ of degree $k$, since each of the $k$ modes must be contracted through a
central term. The lowest power of $c$ available at level $N$ therefore comes
from the single-mode state $L_{-N}\lvert 0 \rangle$, whose norm
$\tfrac{c}{12}N(N^2-1)$ is of degree one. But this state is quasi-primary only
for $N = 2$, since
\begin{equation}
    L_1 L_{-N}\lvert 0 \rangle = (N+1)\,L_{-N+1}\lvert 0 \rangle ,
\end{equation}
which vanishes only when $N = 2$, where the right-hand side is proportional to
$L_{-1}\lvert 0 \rangle$. In that case the unique quasi-primary is the
energy-momentum tensor itself, with $\langle T | T \rangle = c/2$, and one finds
$\chi = 2\delta^2/c$ exactly, so that $\tfrac{c}{\delta}\chi(0|2) = 2\delta$
survives the limit. For every $N \geq 3$, by contrast, a quasi-primary
necessarily contains multi-mode states, its norm grows at least as $c^2$, and
therefore $\chi = O(c^{-2})$, so that $\tfrac{c}{\delta}\chi = O(c^{-1})$
vanishes. 

The same argument applies to the conformal family of a non-identity primary, with the
difference that there is no factor of $c/\delta$ to compensate: the Gram matrix
of the $W$ module already carries one power of $c$, so $\chi(\delta|N) = O(1/c)$
and the limit vanishes at every level $N>0$. At large $c$, therefore, the Jacobi identities collapse dramatically: of all the
blocks contributing to \eqref{general_jacobi}, only the level-$2$ block of the identity family and the primary structure constants involving the primaries survive.

\subsection{Dimension of the polynomial space}
\label{sec:dim_polynomial_space}
Our approach to argue for the exceptional or generic nature of the $\mathcal{W}$-algebras in question involves counting the number of unknowns (collections of OPE coefficients) against the number of constraints (independent conditions coming from Jacobi identities). This involves being able to determine the dimension of the vector space of Fourier mode polynomials occurring in \eqref{general_jacobi}.

Let
$
p_1(m,n,q),\ldots,p_r(m,n,q)\in \mathbb{K}[m,n,q]
$ be a finite collection of polynomials in the three variables \(m,n,q\), with
coefficients in some field \(\mathbb{K}\). To determine $\dim_{\mathbb{K}} \operatorname{span}\{p_1,\ldots,p_r\}$ we note that the polynomial ring $\mathbb{K}[m,n,q]$ has a
canonical vector-space basis given by the monomials
\begin{equation}
    m^a n^b q^c,\qquad a,b,c\in \mathbb{N},
\end{equation}
and therefore every polynomial \(p_i\) can be written uniquely as
\begin{equation}
   p_i(m,n,q)=\sum_{(a,b,c)\in M} c_{i,(a,b,c)}\,m^a n^b q^c,
\end{equation}
where $M$ is the finite set of all monomials that appear in at least one of the
polynomials $p_1,\ldots,p_r$. This expansion is clearly unique.

Thus, after choosing the common monomial set $M$, each polynomial $p_i$
can be specified with a coefficient vector
\begin{equation}
   v_i=\bigl(c_{i,(a,b,c)}\bigr)_{(a,b,c)\in M} \in \mathbb{K}^{|M|}\,,
\end{equation}
allowing us to read-off the dimension of the space as
\begin{equation}
 \dim_{\mathbb{K}} \operatorname{span}\{p_1,\ldots,p_r\}
=
\dim_{\mathbb{K}} \operatorname{span}\{v_1,\ldots,v_r\}.   
\end{equation}
This can be computed by forming a coefficient matrix
\begin{equation}
  A=\begin{pmatrix}
--- v_1 ---\\
--- v_2 ---\\
\vdots\\
--- v_r ---
\end{pmatrix},
\end{equation}
and computing its rank:
\begin{equation}
   \dim_{\mathbb{K}} \operatorname{span}\{p_1,\ldots,p_r\}=\operatorname{rank}(A),
\end{equation}
which can be easily implemented in \texttt{Mathematica}.
    \section{$\mathcal{W}$-algebras with two generators}
   \label{section_twog}
\begin{figure}
    \centering
    \includegraphics[width=0.66\linewidth]{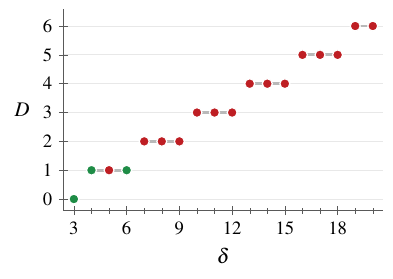}
    \caption{Dimension $D$ of the vector space,  $D = \dim\mathcal{V}_\delta $ given in \eqref{vector_space_twog}, as a function of $\delta$ up to $\delta=10$. The behavior of the plot is given by \eqref{vectorspacedim}. For the green points the algebra is generic. For the red points there are enough restrictions to fix the central charge and the algebra is exceptional.}
    \label{dimV_2gen}
\end{figure}

We start our analysis by considering the simplest extension where only one additional generator $W$ of spin $\delta$ besides the energy-momentum tensor is considered: $\mathcal{W}(2, \delta)$ algebras. In this case there is only one non-trivial Jacobi identity to consider, namely the one with the four simple fields $(WWW|W)$, and the only states that can be exchanged are those with dimension less than $2\delta -1$; therefore, there are only two relevant conformal families to consider: those of the identity and of the primary $W$. It then follows that the only free parameters are the structure constant $C_{WW}^{W}$ and the central charge $c$. In general, these algebras are captured by the fusion rules:
\begin{equation}
    W \times W = \frac{c}{\delta}\mathds{1} + C_{WW}^{W} W\,.
    \label{fussion_rule_2g}
\end{equation}
for which the corresponding Jacobi identity would be:
\begin{align}
       \sum_{N=2}^{2\delta -1 } \left [ \left (\frac{c}{\delta} \right )^2\chi_{\delta}\left (0| N \right ) + \Theta(N-\delta) (C_{WW}^{W})^2 \left (\frac{c}{\delta} \right ) \chi_{\delta}\left (\delta| N  -\delta\right ) \right ]P_{\delta \delta}^{\delta \delta}(N| m,n, q) + \text{cyclic} = 0\,,
\end{align}
where we used the shorthand $\chi_\delta \equiv \chi_{\delta, \delta}^{\delta, \delta}$. Furthermore, by defining the symmetrized polynomial 
\begin{equation}
    \mathcal{P}_{\delta}(N) \equiv P_{\delta \delta}^{\delta \delta}(N| m,n, q) + P_{\delta \delta}^{\delta \delta}(N| q,m,n ) + P_{\delta \delta}^{\delta \delta}(N| n,q,m )\,, 
    \label{polinomails_two_generators}
\end{equation}
we can simply write
\begin{equation}
    \frac{c}{\delta}  \sum_{N=2}^{2\delta -2 } \chi_\delta\left (0| N \right )\mathcal{P}_{\delta}(N) + (C_{WW}^{W})^2\sum_{N=\delta}^{2\delta -2 }  \chi_\delta\left (\delta| N - \delta \right )\mathcal{P}_{\delta}(N) = 0\,.
    \label{two_generator_first}
\end{equation}
Since all the fields being considered in the Jacobi identity are the same, the polynomial $\mathcal{P}_{\delta}(N|m,n,q)$ has an underlying $\mathbb{Z}_3$ symmetry associated with cyclic permutations of the modes $(m,n,q)$. The vector space $\mathcal{V}_\delta$ generated by them is:
\begin{equation}
    \mathcal{V}_\delta =  \{ P_\delta(N): N=2, 4, ..., 2\delta-2 \}.
    \label{vector_space_twog}
\end{equation}
and, as the plot of Fig.~\ref{dimV_2gen} indicates, its dimension grows like  
\begin{equation}
    \dim \mathcal{V}_\delta= \bigg\lfloor{\frac{\delta-1}{3}} \bigg\rfloor\,.
    \label{vectorspacedim}
\end{equation}

Let $\{ P_{1},..., P_{D}\}$ be a basis of this vector space $\mathcal{V}_\delta$. We can decompose every polynomial in this basis,
\begin{equation}
    \mathcal{P}_{\delta}(N) = \sum_{i=1}^{D} \alpha_N^{i} P_{i}\,,
\end{equation}
and write the Jacobi identity as 
\begin{equation}
    \sum_{i=1}^{D} \left ( \frac{c}{\delta}  \sum_{N=2}^{2\delta -2 }  \chi_{\delta,\delta}^{\delta, \delta}\left (0| N \right )\alpha_N^{i}  + (C_{WW}^{W})^2\sum_{N=\delta}^{2\delta -2 }  \chi_{\delta,\delta}^{\delta, \delta}\left (\delta| N - \delta \right )\alpha_N^{i}\right )P_{i}= 0\,.
\end{equation}
Therefore, the Jacobi identity can be expressed as the set of $D$ linearly independent equations:
\begin{equation}
    \frac{c}{\delta}  \sum_{N=2}^{2\delta -2 }  \chi_{\delta,\delta}^{\delta, \delta}\left (0| N \right )\alpha_N^{i}  + (C_{WW}^{W})^2\sum_{N=\delta}^{2\delta -2 }  \chi_{\delta,\delta}^{\delta, \delta}\left (\delta| N-\delta \right )\alpha_N^{i}= 0\,, \hspace{0.5cm} i=1, ..., D.
    \label{jacobi decomposition}
\end{equation}
More compactly, the Jacobi identities can be summarized as:
\begin{equation}
     \mathcal{J}_i(c, C_{WW}^W) \equiv R^{0}_i(c)  + (C_{WW}^{W})^2 R_i^\delta(c) = 0\,, \hspace{0.5cm} i=1, ..., D,
     \label{Jacobi_twoGenerators}
\end{equation}
where $R^{0}_i(c)$ and $R_i^\delta(c) $ are rational functions of the central charge and of $\delta$ that can be read-off from Eq.~\eqref{jacobi decomposition}. 

It is clear that for every $\delta>6$ we have $D\geq2$ which suggests that every such algebra is exceptional, since in principle there are enough restriction to fix the central charge. In what follows, we prove this by considering the form of the identity in the large $c$ limit.

\subsection{Exceptional algebras}

We begin by distinguishing the case of even vs odd $\delta$. For odd $\delta$, the structure constant is zero by parity, and therefore the only unknown is the central charge. Therefore, it follows immediately that $D\geq1$ is enough to fix the central charge to isolated finite values, which happens for every $\delta>3$. 

\begin{result}
  Any bosonic $\mathcal{W}(2, \delta)$ algebra with odd $\delta\geq4$ is exceptional. 
\end{result}

For $\delta$ even the argument is slightly more involved. In principle, two independent restriction would generically fix both the structure constant and the central charge but this counting argument does not discard the possibility of degenerate solutions of the structure constant such that the central charge remains a free parameter. It can be easily shown that this is not the case by considering the large $c$ limit of the identity. Using the behavior of the $\chi$ coefficients in this limit, the identity \eqref{Jacobi_twoGenerators} becomes
\begin{equation}
    2\delta P_{\delta}(2)+ (C_{WW}^W)^2_{\rightarrow\infty} P_\delta (\delta) = 0\,,
\end{equation}
where the limit of the OPE coefficient $(C_{WW}^W)^2_{\rightarrow\infty}$ can easily be seen to be finite.
The crucial point is that for $\delta>6$, $P_\delta(2)$ and $P_\delta(\delta)$ are linearly independent and therefore the identity would imply $\delta=0$.
Therefore, for such cases the algebra is not associative in that limit and therefore it must be exceptional: 
\begin{result}
  Any bosonic $\mathcal{W}(2, \delta)$ algebra with $\delta>6$ is exceptional. 
  \label{result_two_gen}
\end{result}

By studying the system of equations in \eqref{Jacobi_twoGenerators} and by computing the coefficients $\chi$ via Zamolodchikov recursion, we were able find the values of the central charge for which these algebras exists for $\delta\lesssim100$, extending the list known in the literature \cite{HowComplete,Flohr:1992wi} with some new sporadic solutions at $\delta=12$. Our results are summarized in Appendix \ref{app:newW2d}.

 \section{$\mathcal{W}$-algebras with an $N$-uplet of generators}\label{sec:multiplet}
We now consider a slightly more general algebra, namely an algebra generated by an $N$-dimensional multiplet of primary fields with the same spin.
These algebras were considered in \cite{multiplet_Kausch}, and partial results were obtained by exploiting the underlying symmetries of such algebras in a group-theory language. Indeed, due to the special symmetry properties specific to such algebras, the structure constants obey rigid tensorial conditions due to the $O(N)$ symmetry rotating the generators. Here, we approach these algebras by doing a more detailed analysis of the distinct Jacobi identities.

We denote by $\mathcal{W}(2, \{\delta\}_n)$ an algebra with $n$ generators of spin $\delta$, namely $W_1, \dots, W_n$. This case is more difficult than the algebras generated by only two generators, because we now have a more general set of Jacobi identities with more freedom to choose up to four different simple generators $(ijk|l)$. Yet, it is still much more manageable than a generic bosonic $\mathcal{W}$-algebra, mainly because there are no composite primary fields appearing in the Jacobi identities.

The general set of fusion rules for the $\mathcal{W}(2, \{\delta\}_n)$ algebra is given by\footnote{To be consistent with index conventions for the OPE coefficients, here we use the multiplet index $i$ as a subscript rather than a superscript. We always use $a,b,c,\dots$ and $i,j,k,\dots$ to label different generators and $m,n,p,\dots$ to denote mode numbers, so we expect the varying placement of the labels to not cause any confusion.}
\begin{equation}
    W_i \times W_j = \frac{c}{\delta}\delta_{ij}\mathds{1} + \sum_k C_{ij}^k W_k\,.
\end{equation}
Let us start by considering the general form of the Jacobi identities $(ijk|l)$ for such an algebra. Returning to Eq.~\eqref{general_jacobi} and considering that the different primaries that can appear in the commutators are orthogonal, we denote the sum of products of structure constants that appear on the identities by 
\begin{equation}
    \lambda_{ijkl} \equiv \sum_pC_{ij}^pC_{kl}^p 
\end{equation}
and once again divide the contributions of the vacuum and of the other conformal families in order to write
\begin{align}
   \sum_{N=2}^{2\delta - 1 } \bigg[ &
   \left ( \frac{c}{\delta} \delta_{ij}\delta_{lq}\chi_\delta(0|N) + \Theta (N- \delta) \lambda_{ijlq} \chi_\delta(\delta|N-\delta) \right ) p_\delta(N| m,n, q) \nonumber\\
   +&  \left ( \frac{c}{\delta} \delta_{qi}\delta_{lj}\chi_\delta(0|N) + \Theta (N- \delta) \lambda_{qilj} \chi_\delta(\delta|N-\delta) \right )p_\delta(N| q,m, n)   \nonumber \\
  + &  \left ( \frac{c}{\delta} \delta_{jq}\delta_{li}\chi_\delta(0|N) + \Theta (N- \delta) \lambda_{jqli}  \chi_\delta(\delta|N-\delta) \right )p_\delta(N| n,q, m)  \bigg ] =0\,,
  \label{multiplet}
\end{align}
where there is an implicit sum over $p=1,\dots,n$, corresponding to the generators $W_1, \dots, W_n$ and we once again use the shorthands $\chi_\delta \equiv \chi_{\delta, \delta}^{\delta, \delta}$ and $p_\delta(N|m,n, q) \equiv p_{\delta \delta N }(m,n ) p_{\delta  N \delta }(q, m+ n)$ with the general definitions given in Eqs.~\eqref{coeficient} and \eqref{polinomial_product}, respectively.

For the case of $\mathcal{W}(2, \delta)$ algebras discussed in the last section, there was either a single unknown structure constant, or none at all, depending on the parity of the additional generator. For this more general case, the number of structure constants depends not only on the parity of $\delta$ but also on the value of $n$. If $\delta$ is odd, then, by parity, only the constants relating three different fields can be non-zero. The number is therefore given by:
\begin{equation}
    \binom{n}{3} = \frac{n(n-1)(n-2)}{6}\,, \hspace{0.5cm} \text{for $n\geq 3$} \hspace{0.5cm} \text{(odd $\delta$)}\,.
\end{equation}
On the other hand, if $\delta$ is even, the number of structure constants is
\begin{equation}
    \binom{n}{3}+\binom{n}{2}+\binom{n}{1} = \frac{n}{6}\left(n^2+5\right) \hspace{0.5cm} \text{(even $\delta$)}\,.
\end{equation}

In order to understand how these structure constants can be fixed, we must consider the role of the different Jacobi identities. We focus our attention on this question in what follows.

\subsection{Structure and solutions of the Jacobi identities}

For the case of $\mathcal{W}(2, \delta)$, where there was only a single additional conformal family, there was only one non-trivial Jacobi identity. In this more general case, with $n$ different primaries, there are different classes of Jacobi identities depending on the types of fields involved. Organizing and classifying them is important in order to correctly identify the dimensions of the polynomial vector spaces involved: they can be reduced when two or more fields are identical. In particular, we have the following possibilities:

\begin{enumerate}
    \item All four fields are the same $(iii|i)$ ;
    \item Three fields are the same and one is different $(iii|j)$ ;
    \item Two pairs of the same fields $(iij|j)$;
    \item Two fields are the same and the other two are different $(iij|l)$ ;
    \item All the fields are different $(ijq|l)$.
\end{enumerate}

We will now analyze each case separately.

\paragraph{Identity $(iii|i)$}
For this case, the general identity reorganizes into
\begin{equation}
    \frac{c}{\delta} \sum_{N=2}^{2\delta -2 } \chi_{\delta}\left (0| N \right )\mathcal{P}_{\delta}(N) + \lambda_{iiii} \sum_{N=\delta}^{2\delta -2 }   \chi_{\delta}\left (\delta| N - \delta \right )\mathcal{P}_{\delta}(N) = 0.
    \label{multiplet_iiii}
\end{equation}

This equation corresponds precisely to the condition that was obtained for the two-generator case (Eq.~\eqref{two_generator_first}), with the difference that instead of a single structure constant squared $(C_{WW}^{W})^2$, we now have $\lambda$ which is a sum of squares. Note in particular that $\lambda = 0$ for every odd $\delta$. The implication of this single fact alone is that: 
\begin{result}
    Let $\mathcal{C}_n$ be the values of the central charge for which $\mathcal{W}(2, \{\delta\}_n)$ exists. Then $\mathcal{C}_n \subseteq \mathcal{C}_1$.
    \label{multiplet_exceptional}
\end{result}
This result, which follows from the analysis of the simplest Jacobi identity, is enough to conclude that:
\begin{corollary}
    Every $\mathcal{W}(2, \{\delta\}_{n\in \mathbb{N}})$ with $\delta>6$ is exceptional.
    \label{corollary1}
\end{corollary}
The statement made for the values of the central charge can be made in the same way for the structure constants. More concretely, we have that
\begin{equation}
    \lambda_{iiii} = \left(C_{WW}^W\right)^2\,,
\end{equation}
where $C_{WW}^W$ is the value of the structure constant that appears in $\mathcal{W}(2, \delta)$.

\paragraph{Identity $(iii|j)$ }

In this case, the general identity reorganizes into
\begin{equation}
    \lambda_{iiji}\sum_{N=\delta}^{2\delta -2 }  \chi_\delta\left (\delta| N - \delta \right )\mathcal{P}_{\delta}(N) = 0\,.
    \label{multiplet_iiij}
\end{equation}
Note, in particular, that there is no contribution from the conformal family of the identity.
For odd $\delta$, parity imposes that $C_{ii}^p =0$ and therefore the condition is trivially satisfied. The implications of this identity will be discussed later, when we combine them with the constraints resulting from the $(iij|l)$ Jacobi identity. At this point, however, we can state that for general $\mathcal{W}(2, \{ \delta\}_{n>1})$ algebras we either have $\lambda_{iiji}=0$ or  
\begin{equation}
    \sum_{N=\delta}^{2\delta -2 }  \chi_\delta\left (\delta| N - \delta \right )\mathcal{P}_{\delta}(N) = 0\,.
\end{equation}
In the second scenario, \eqref{multiplet_iiii} would imply that only the values of the central charge for which $\mathcal{W}(2, \delta)$ exists with $C_{WW}^W=0$ survive. We shall see that this is not the case, and indeed $\lambda_{iiji}=0$.

\paragraph{Identity $(iij|j)$ }
\label{sec_idenitity}
\sloppy
The set of structure constants that can appear in this identity is $\{\lambda_{iijj},\lambda_{jiji}, \lambda_{ijji}\}$
If $\delta$ is even, the last two elements of the set are exactly the same. On the other hand, if $\delta$ is odd, they are related by a minus sign. With this consideration in mind, the Jacobi identity can be written as:
\begin{align}
    &\frac{c}{\delta}\sum_{N=2}^{2\delta-2} \chi_\delta(0|N) P^{(1)}_\delta (N)
    +\lambda_{iijj}\sum_{N= \delta}^{2\delta-2}\chi_\delta(\delta |N-\delta) P^{(1)}_\delta (N)  +
    \lambda_{ijij}\sum_{N= \delta}^{2\delta-1}\chi_\delta(\delta |N-\delta) P^{(2)}_{\delta, \pm}(N) =0\,,
    \label{identity_{iijj}}
\end{align}
where
\begin{align}
    &P^{(1)}_\delta (N)  \equiv P_{\delta \delta}^{\delta \delta}(N| m,n, q)\,, 
    \label{poli1(iijj)}\\
    &P^{(2)}_{\delta, \pm} (N)  \equiv P_{\delta \delta}^{\delta \delta}(N|q, m, n) \pm  P_{\delta \delta}^{\delta \delta}(N|n, q, m)\,,
    \label{poli2(iijj)}
\end{align}
 \fussy
where the condition with $+$ applies to even $\delta$ and the condition with $-$ applies to odd $\delta$ as a consequence of the behavior of the OPE coefficients under parity.

Unlike the previous identities, where all the terms were grouped together, yielding a single set of polynomials $\mathcal{P}_\delta(N)$, this identity is particularly interesting because it allows us to divide the polynomials into two different sets, namely $\{ P^{(1)}_\delta (N) \}$ and $\{ P^{(2)}_{\delta, \pm} (N) \}$. This breaks the previous $\mathbb{Z}_3$ symmetry, which results in higher-dimensional vector spaces and therefore more restrictions. To make this precise, let us define the vector space
\begin{align}
    &\widetilde{\mathcal{V}}_{\delta, \pm} =  \left ( \{P^{(1)}_\delta(N): N= 2, \dots, 2\delta-2 \} \cup \{P^{(2)}_{\delta,\pm}(N): N= \delta, \dots, 2\delta-1 \}\right )\,.
\end{align}
We can explicitly compute the dimensions of these spaces for small values of $\delta$ and we obtain
\begin{align}
    \dim \widetilde{\mathcal{V}}_{\delta, \pm} = \delta-1\,.
    \label{Vtilde}
\end{align}

This means that for identities of this class there are three times more restrictions than for the previous ones. This is by itself a relevant fact: Jacobi identities involving different types of fields have less permutation symmetry, yielding higher-dimensional polynomial vector spaces and therefore imposing stronger restrictions. Moreover, the dimension of both vector spaces corresponds exactly to the number of $P_1(N)$ polynomials, which are indeed linearly independent among each other. This is an important fact because, for odd $\delta$, it follows from parity that $\lambda_{iijj}=0$ for all $n$ and, in the particular case of only two primary generators ($n=2$), the primaries $p$ that are being summed over in $\lambda_{ijij}$ can only be $i$ and $j$ themselves, and it follows that we must also have $\lambda_{ijij}=0$. Therefore, the identity collapses to only the first sum, 
\begin{equation}
    \frac{c}{\delta}\sum_{N=2}^{2\delta-1} \chi_\delta(0|N) P^{(1)}_\delta (N)  = 0,
\label{multiplet_iijj_strcuture}
\end{equation}
and since all of these polynomials are linearly independent, this would imply once again that $2\delta=0$. We are then lead to the following result:
\begin{result}
    There are no algebras $W(2, \{ \delta \}_n )$ with odd $\delta$ for $n=2$.
\end{result}
What was crucial for this result is that, for $n=2$, the structure constants are necessarily zero. We can extend this idea to more general algebras, with even values of $\delta$ and higher values of $n$, in the following form:
\begin{result}
    There are no algebras $\mathcal{W}(2, \{ \delta\}_{n>1})$ with vanishing structure constants.
\end{result}
These two results were first discussed in \cite{multiplet_Kausch}.

\medskip

Let us continue analyzing the Jacobi identity $(iij|j)$. By using the explicit expressions of the coefficients, we can find the solutions of \eqref{identity_{iijj}} for specific values of $\delta$. In practice, we can decompose every $P_{\pm}^{(2)}(N)$  in the basis of $P_\delta^{(1)}(N)$ polynomials in order to formulate a system of equations. This was done explicitly and the results are summarized in Table~\ref{delta.solutions}.
\begin{table}[h]
  \centering
  \setlength{\tabcolsep}{14pt}
  \renewcommand{\arraystretch}{1.5}
  \setlength{\aboverulesep}{0pt}
  \setlength{\belowrulesep}{0pt}
  \begin{tabular}{@{}c|c@{}}
$\delta$ & Solutions \\
\midrule

\multirow{2}{*}{$3$}
& $\left\{c \to -30,\ \lambda_2 \to 2\right\}$ \\
& $\left\{c \to -2,\ \lambda_2 \to -\frac{50}{3}\right\}$ \\

\multirow{2}{*}{$4$}
& $\left\{c \to -\frac{656}{11},\ \lambda_1 \to -\frac{72}{31},\ \lambda_2 \to \frac{72}{31}\right\}$ \\
& $\left\{c \to 1,\ \lambda_1 \to -\frac{50}{3},\ \lambda_2 \to \frac{50}{3}\right\}$ \\

$5$
& $\left\{c \to -7,\ \lambda_2 \to \frac{1764}{5}\right\}$ \\

$6$
& No solutions \\

$7$
& $\left\{c \to -\frac{25}{2},\ \lambda_2 \to -\frac{61347}{14}\right\}$ \\

$8$
& No solutions \\

$9$
& $\left\{c \to -\frac{91}{5},\ \lambda_2 \to \frac{2149004}{45}\right\}$ \\

$10$
& $\left\{c \to -2,\ \lambda_1 \to \frac{352836}{5},\ \lambda_2 \to -\frac{352836}{5}\right\}$ \\

$11$
& $\left\{c \to -24,\ \lambda_2 \to -\frac{5425108}{11}\right\}$ \\

$12$
& No solutions \\

$13$
& $\left\{c \to -\frac{209}{7},\ \lambda_2 \to \frac{4058091250}{819}\right\}$ \\

$14$
& No solutions \\

\multirow{2}{*}{$15$}
& $\left\{c \to -\frac{143}{4},\ \lambda_2 \to -\frac{2155487205}{44}\right\}$ \\
& $\left\{c \to 0,\ \lambda_2 \to \frac{1590771770}{11}\right\}^{*}$ \\

$16$
& $\left\{c \to -7,\ \lambda_1 \to \frac{1146054065}{2},\ \lambda_2 \to -\frac{1146054065}{2}\right\}$ \\

\end{tabular}

\caption{Solutions found for $3\leq\delta\leq16$, where $\lambda_1 \equiv \lambda_{iijj}$ and $\lambda_2 \equiv \lambda_{ijij}$. The values for $\delta = 4$ were presented in \cite{KauschJacobi} in the context of the study of the $\mathcal{W}(2,4,4)$ algebra. The values of the central charge for $\delta=3,5,7$ were also presented in \cite{Bouwknegt_extended}. The solution marked with $^*$ is degenerate, since the norm $c/\delta$ of the generators vanishes.}
\label{delta.solutions}
\end{table} This table of solutions, together with result~\ref{corollary1}, lead the following result: 
\begin{result}
    There is no generic $\mathcal{W}(2, \{\delta \}_{n>1})$ algebra for $\delta\geq3$. 
\end{result}

We finish the analysis of this identity by relating it to the constraints coming from $(iiii)$. After all, one could naively think that the solutions and the values of the central charge presented in Table~\ref{delta.solutions} are not compatible with the previous system of equations. The reason why this is not a serious concern is the following result:
\begin{result}
    The Jacobi identity $(iij|j)$ (with $i\neq j$) implies the Jacobi identity $(iii|i)$.
\end{result}
Let us prove this result. The relation between the two identities is made explicit by performing a cyclic permutation of the indices. Consider first the case of odd $\delta$.
For simplicity of notation, we define 
\begin{align}
    & T_1^N = p_{\delta \delta N}(m,n)p_{\delta N \delta} (q, m+n )\,,\\
    & T_2^N = p_{\delta \delta N}(q,m)p_{\delta N \delta} (n, q+m )\,, \\
    & T_3^N = p_{\delta \delta N}(n,q)p_{\delta N \delta} (m, n+q )\,,
\end{align}
and
\begin{equation}
    \alpha_N = \frac{c}{\delta} \chi_\delta(0|N), \hspace{0.8cm} \beta_N =  \chi_\delta(\delta|N-\delta)\,.
\end{equation}
Equation \eqref{identity_{iijj}} can then be written as 
\begin{equation}
    \sum_{N=2}^{2\delta-2} \alpha_N T_1^N + \lambda_{ijij} \sum_{N=\delta}^{2\delta-1} \beta_N \left ( T_2^N- T_3^N\right ) = 0\,.
\end{equation}
By applying the cyclic permutation of the indices $(m,n,q)$ that sends $T_1 \rightarrow T_2,\ T_2 \rightarrow T_3,\ T_3 \rightarrow T_1$ once and twice, we obtain the two additional equations
\begin{align}
    \sum_{N=2}^{2\delta-2} \alpha_N T_2^N + \lambda_{ijij} \sum_{N= \delta}^{2\delta-1} \beta_N \left ( T_3^N- T_1^N\right ) &= 0\,, \\
    \sum_{N=2}^{2\delta-2} \alpha_N T_3^N + \lambda_{ijij} \sum_{N=\delta}^{2\delta-1} \beta_N \left ( T_1^N- T_2^N\right ) &= 0\,.
\end{align}
By adding the three equations, we obtain
\begin{equation}
    \sum_{N=2}^{2\delta-2} \alpha_N  \left ( T_1^N+ T_2^N +T_3^N\right ) = 0\,,
\end{equation}
which exactly corresponds to Eq.~\eqref{multiplet_iiii}. Therefore, we conclude that, for odd $\delta$, the condition $(iijj)$ implies $(iiii)$. For the even $\delta$ case, we can proceed in the same way and write the set of identities:
\begin{align}
    \sum_{N=2}^{2\delta-2} \alpha_N T_1^N + \lambda_{iijj} \sum_{N= \delta}^{2\delta-1} \beta_N  T_1^N  + \lambda_{ijij} \sum_{N= \delta}^{2\delta-1} \beta_N \left ( T_2^N +T_3^N\right ) = 0\,, \\
    \sum_{N=2}^{2\delta-2} \alpha_N T_2^N + \lambda_{iijj} \sum_{N= \delta}^{2\delta-1} \beta_N  T_2^N  + \lambda_{ijij} \sum_{N= \delta}^{2\delta-1} \beta_N \left ( T_3^N +T_1^N\right ) = 0\,, \\
    \sum_{N=2}^{2\delta-2} \alpha_N T_3^N + \lambda_{iijj} \sum_{N= \delta}^{2\delta-1} \beta_N  T_3^N  + \lambda_{ijij} \sum_{N= \delta}^{2\delta-1} \beta_N \left ( T_1^N +T_2^N\right ) = 0\,.
\end{align}
Adding these equations, we have
\begin{equation}
    \sum_{N=2}^{2\delta-2} \alpha_N \left ( T_1^N+ T_2^N +T_3^N\right ) + ( \lambda_{iijj} + 2 \lambda_{ijij})\sum_{N= \delta}^{2\delta-1} \beta_N  \left ( T_1^N+ T_2^N +T_3^N\right ) = 0\,,
\end{equation}
which corresponds to Eq.~\eqref{multiplet_iiii} by identifying
\begin{equation}
    \lambda_{iiii} \equiv \lambda_{iijj} + 2\lambda_{ijij}\,.
    \label{cyclic}
\end{equation}

\paragraph{Identity $(iij|l)$ }
For this identity, we have
\begin{align}
    &\lambda_{iilj}\sum_{N= \delta}^{2\delta-2}\chi_\delta(\delta |N-\delta) P^{(1)}_\delta (N)  +
    \lambda_{ijli}\sum_{N= \delta}^{2\delta-1}\chi_\delta(\delta |N-\delta) P^{(2)}_{\delta, \pm} (N) =0\,.
    \label{iijl}
\end{align}
Once again, for odd $\delta$, $\lambda_{iilj}$ must vanish by parity and we note that the conformal family of the identity does not appear. The set of relevant polynomials for this identity is the same as for the previous one. For the case of odd $\delta$, the system of equations implies that either $ \lambda_{ijli}=0$
or 
\begin{equation}
    \sum_{N= \delta}^{2\delta-1}\chi_\delta(\delta |N-\delta) P^{(2)}_{\delta, -} (N) = 0\,.
\end{equation}
However, this last condition, together with Eq.~\eqref{identity_{iijj}}, would imply the condition \eqref{multiplet_iijj_strcuture}, leading to the contradiction already explained. Therefore, it follows that:
\begin{result}
    For any $\mathcal{W}(2, \{\delta\}_{n\geq3})$ with odd $\delta$, we must have that
    \begin{equation}
        \lambda_{ijli} = 0
    \end{equation}
    for all the structure constants. 
\end{result}
By the same reasoning as before we note that if $n=3$ this is trivially satisfied by parity, because the primaries that can be summed over are always either $i$, $j$, or $l$, and therefore the respective structure constants vanishes.

In the case of even $\delta$, both terms can contribute. In order to analyze them, it is useful to go back to the identity $(iij|j)$ and define, in the notation introduced above,
\begin{equation}
    \mathcal{A}_a \equiv \sum_{N=2}^{2\delta-2}\alpha_N T_a^N\,, \hspace{0.8cm} \mathcal{B}_a \equiv \sum_{N=\delta}^{2\delta-2}\beta_N T_a^N\,, \hspace{0.8cm} a=1,2,3\,,
\end{equation}
so that \eqref{identity_{iijj}} now reads
\begin{equation}
    \mathcal{A}_1 + \lambda_{iijj}\,\mathcal{B}_1 + \lambda_{ijij}\left(\mathcal{B}_2+\mathcal{B}_3\right)=0\,.
    \label{iijj_AB}
\end{equation}
Since the polynomials $T_1^N$ are linearly independent, and since $T_1^2$ appears in $\mathcal{A}_1$ with the coefficient $\alpha_2=2\delta\neq0$ but does not appear in $\mathcal{B}_1$, there is no constant $x$ for which $\mathcal{A}_1+x\,\mathcal{B}_1=0$. Equation \eqref{iijj_AB} then implies that
\begin{equation}
    \lambda_{ijij}\neq0\,, \hspace{0.8cm} \mathcal{B}_1+\mathcal{B}_2+\mathcal{B}_3\neq0\,, \hspace{0.8cm} \mathcal{B}_1\neq\mathcal{B}_2\,,
    \label{nondegenerate}
\end{equation}
because if any of these conditions failed the identity would reduce to the form $\mathcal{A}_1+x\,\mathcal{B}_1=0$, with $x=\lambda_{iijj}$, $x=\lambda_{iijj}-\lambda_{ijij}$ and $x=\lambda_{iijj}+2\lambda_{ijij}$, respectively.\footnote{If $\mathcal{B}_1=\mathcal{B}_2$, a cyclic permutation of $(m,n,q)$ gives $\mathcal{B}_2=\mathcal{B}_3$.}

In the same notation, the identity $(iij|l)$ is $\lambda_{iilj}\,\mathcal{B}_1+\lambda_{ijli}\left(\mathcal{B}_2+\mathcal{B}_3\right)=0$. By adding its three cyclic permutations we obtain $(\lambda_{iilj}+2\lambda_{ijli})(\mathcal{B}_1+\mathcal{B}_2+\mathcal{B}_3)=0$, and by subtracting two of them $(\lambda_{iilj}-\lambda_{ijli})(\mathcal{B}_1-\mathcal{B}_2)=0$. It then follows from \eqref{nondegenerate} that, for every even $\delta$,
\begin{equation}
\lambda_{iilj} = \lambda_{ijli}=0\,.
    \label{iijl_conditions}
\end{equation} 
In the same way, the identity $(iii|j)$ is $\lambda_{iiji}\left(\mathcal{B}_1+\mathcal{B}_2+\mathcal{B}_3\right)=0$, and therefore 
\begin{equation}
    \lambda_{iiij}=0,
    \label{iiij_condition}
\end{equation}
as we had anticipated in the discussion of \eqref{multiplet_iiij}.
These conditions represent strong constraints on the values of the structure constants and, in general, may not be compatible with the conditions already found from previous identities. In particular, it can be shown that: 
\begin{result}
    For even $\delta\geq4$ every $\mathcal{W}(2, \{ \delta\}_{n\geq3})$ is inconsistent, and every $\mathcal{W}(2,\{\delta\}_2)$ satisfies $\lambda_{iijj}=-\lambda_{ijij}$.
    \label{even_multiplets}
\end{result}
In order to prove this, we regard the OPE coefficients as vectors
\begin{equation}
    C_{ij} = \left(C_{ij}^1,\ldots,C_{ij}^n\right) \in \mathbb{C}^n,
\end{equation}
with the bilinear pairing $C_{ij}\cdot C_{kl}=\sum_p C_{ij}^p C_{kl}^p=\lambda_{ijkl}$.
From Eq.~\eqref{cyclic}, coming from $(iiii)$, and from the definition of the constants that appear in $(iijj)$, we have
\begin{equation}
    C_{ii} \cdot C_{ii} = \lambda_{iijj}+2\lambda_{ijij}\,, \hspace{0.8cm}
    C_{ii} \cdot C_{jj} = \lambda_{iijj}\,, \hspace{0.8cm}
    C_{ij} \cdot C_{ij} = \lambda_{ijij}\neq0\,,
    \label{B_ij-nonzero}
\end{equation}
where, by \eqref{nondegenerate}, $\lambda_{iijj}$ and $\lambda_{ijij}$ are the same for every pair $i\neq j$. The $n\times n$ Gram matrix of the vectors $C_{ii}$ is then
\begin{equation}
    G_n = 2\lambda_{ijij}\,I_n+\lambda_{iijj}\,J_n\,,
\end{equation}
where $I_n$ is the identity matrix and $J_n$ is the matrix with all
entries equal to one. Its determinant is
\begin{equation}
    \det G_n = \left(2\lambda_{ijij}\right)^{n-1}\left(2\lambda_{ijij}+n\lambda_{iijj}\right)\,.
    \label{gram}
\end{equation}
On the other hand, conditions \eqref{iijl_conditions} and \eqref{iiij_condition} give
\begin{equation}
    C_{kk} \cdot C_{ij} = 0 \qquad \text{for every } k \text{ and } i\neq j\,.
    \label{orthogonality}
\end{equation}
If $\det G_n$ were non-zero, the vectors $\{C_{ii}\mid i=1,\ldots,n\}$ would form a basis of $\mathbb{C}^n$ and, since the pairing is nondegenerate, \eqref{orthogonality} would imply $C_{ij}=0$, contradicting \eqref{B_ij-nonzero}. Therefore, the determinant must vanish and
\begin{equation}
    \lambda_{iijj} = -\frac{2}{n}\,\lambda_{ijij}\,.
\end{equation}
For $n=2$ this is the relation $\lambda_{iijj}=-\lambda_{ijij}$. For $n\geq3$, let us consider only the first $n-1$ vectors $C_{ii}$. Their Gram determinant is
\begin{equation}
    \det G_{n-1} = \left(2\lambda_{ijij}\right)^{n-2}\left(2\lambda_{ijij}+(n-1)\lambda_{iijj}\right) = \frac{1}{n}\left(2\lambda_{ijij}\right)^{n-1}\neq0\,,
\end{equation}
so they are linearly independent. The vectors $C_{12}$ and $C_{13}$ are orthogonal to all of them by \eqref{orthogonality}, orthogonal to each other by \eqref{iijl_conditions}, and satisfy $C_{12}\cdot C_{12}=C_{13}\cdot C_{13}=\lambda_{ijij}\neq0$. We would then have $n+1$ linearly independent vectors in $\mathbb{C}^n$, which is impossible. This proves the result.

We then conclude that an extended conformal algebra generated by a multiplet of $n>1$ primary fields of the same even spin must have exactly two generators. From the solutions of the identity $(iij|j)$, the possible algebras with $\delta\leq80$ are $\mathcal{W}(2,4,4)$ at $c=-\frac{656}{11}$ and $\mathcal{W}(2,\delta,\delta)$ with
\begin{equation}
    c = \frac{(2-\delta)(\delta-7)}{\delta+2}\,, \hspace{0.8cm} \delta=4,10,16,\dots
\end{equation}

\paragraph{Identity $(ijq|l)$ } 
This identity involves four different generators. Since we have just shown that for even $\delta$ there are at most two, it is only relevant in the case of odd $\delta$, for which it becomes
\begin{align}
   \sum_{N=\delta}^{2\delta - 1 }\chi_{\delta}(\delta|N-\delta) \bigg[ 
   \lambda_{ijlq} p_\delta(N| m,n, q) 
   + \lambda_{qilj}  p_\delta(N| q,m, n)   
  +    \lambda_{jqli}   p_\delta(N| n,q, m)  \bigg ] =0\,.
  \label{multiplet_ijlk}
\end{align}

Once again, for $n=4$, the primary $p$ being summed is always $i$, $j$, $q$, or $l$, and therefore this condition is trivially satisfied. For $n\geq5$, we solved the system at the values of the central charge found from the identity $(iij|j)$. For $c=-30$ ($\delta=3$) we obtained $\lambda_{ijlq}=\lambda_{qilj}=\lambda_{jqli}$, with an arbitrary common value, while for all the other solutions with odd $\delta<80$ we obtained
\begin{equation}
    \lambda_{ijlq}=\lambda_{qilj}=\lambda_{jqli}=0\,.
    \label{ijql_conditions}
\end{equation}
This suggests a direct consequence for the number of generators:
\begin{result}
    If $\delta$ is odd and \eqref{ijql_conditions} is satisfied, then $\mathcal{W}(2,\{\delta\}_{n>1})$ can only exist for $n=3$.
\end{result}
In order to prove this, we once again use the vectors $C_{ij}$. For different $i$, $j$, $l$ and $q$, the identities $(iijj)$, $(iijl)$ and $(ijql)$ give
\begin{equation}
    C_{ij}\cdot C_{ij} = \lambda_{ijij}\neq0\,, \hspace{0.8cm} C_{ij}\cdot C_{il}=0\,, \hspace{0.8cm} C_{ij}\cdot C_{lq}=0\,.
\end{equation}
The $n(n-1)/2$ vectors $C_{ij}$ with $i<j$ are therefore orthogonal to each other and have a non-zero norm, which means that they are linearly independent. Since they belong to $\mathbb{C}^n$, we must have $n(n-1)/2\leq n$, that is, $n\leq3$, and we have already shown that $n=2$ is inconsistent. For $n=3$, the only independent structure constant satisfies $(C_{12}^3)^2=\lambda_{ijij}$, and so $C_{ij}^k=\pm\sqrt{\lambda_{ijij}}\,\epsilon_{ijk}$. These are the algebras with $SO(3)$ symmetry found in \cite{multiplet_Kausch}.

The only solution for which \eqref{ijql_conditions} does not have to be satisfied is $c=-30$ ($\delta=3$). In this case the argument above does not apply, and other values of $n$ beyond $3$ might be allowed. We shall not elaborate on this scenario here.

\subsection{Summary of consistent algebras}

Here, we briefly summarize the results obtained in the previous section. With the exception of a few isolated cases, all the solutions that we found for $3\leq\delta\leq80$ have the central charge of the minimal models $\mathcal{M}(1,q)$,
\begin{equation}
    c = 1- \frac{6(q-1)^2}{q}\,,
    \label{c_1q}
\end{equation}
and belong to one of two families:
\begin{itemize}
    \item For odd spin, $\delta=2q-1$ with $q\geq2$, the algebras are generated by $n=3$ fields. This series was conjectured in \cite{Blumenhagen_paper}, and its existence was proven in \cite{multiplet_Kausch}. These are the so-called triplet algebras.
    \item For even spin, $\delta=6q-2$ with $q\geq1$, the algebras are generated by $n=2$ fields. A construction of $\mathcal{W}(2,4,4)$ can be found for example in \cite{KauschJacobi}, while the algebras with $\delta=6q-2$ and $q\geq2$ first appeared in \cite{KauschCuriosities1995,ADE_triplet}.
\end{itemize}
The exceptions are $c=-30$ for $\delta=3$ \cite{Bouwknegt_extended} and $c=-\frac{656}{11}$ for $\delta=4$ \cite{KauschJacobi}, which do not belong to any of the families, and $c=0$ for $\delta=15$. The last one is degenerate, since the norm $c/\delta$ of the generators vanishes, but a triplet of fields of spin $15$ is known to generate a closed algebra for this central charge \cite{Nichols_triplet}.

Based on these results, we conjecture that the only possible non-zero values of the central charge for which $\mathcal{W}(2,\{ \delta\}_{n>1} )$ algebras exist are those presented in Table~\ref{tab:exceptional_delta}, where we used \eqref{c_1q} to write $c$ in terms of $\delta$. Note that the identities considered here are necessary conditions. In particular, for $c=-30$, determining the existence of the algebra and the allowed values of $n$ would require a more careful study of the full set of Jacobi identities and of their implications for the structure constants. 
\begin{table}[h]
  \centering
  \setlength{\tabcolsep}{14pt}
  \renewcommand{\arraystretch}{1.5}
  \setlength{\aboverulesep}{0pt}
  \setlength{\belowrulesep}{0pt}
  \begin{tabular}{@{}c|c@{}}
        $\delta$ & central charge \\
        \midrule
        $\delta \in 2\mathbb{Z}+1$ & \rule{0pt}{1.9em}$\dfrac{(2-\delta)(3\delta-1)}{\delta+1}$ \\[8pt]
        $\delta \in 6\mathbb{Z}+4$ & $\dfrac{(2-\delta)(\delta-7)}{\delta+2}$ \\[8pt]
        $3$ & $-30$ \\
        $4$ & $-\dfrac{656}{11}$ \\[4pt]
    \end{tabular}
    \caption{Conjecture of the only possible non-zero values of the central charge for which $\mathcal{W}(2,\{\delta\}_{n>1})$ algebras exist, for $\delta\geq3$. The first two lines are the two infinite families and the last two are the isolated solutions.}
    \label{tab:exceptional_delta}
\end{table}

\section{General $\mathcal{W}$-Algebras}\label{sec:general}

We now turn our attention to more general algebras, with an arbitrary number of generators with any spin. Before going into the analysis of particular Jacobi identities, we will first do some general comments regarding the structure of the fusion rules that will allow us to extend the results we have already established to a broader class of algebras. 

\subsection{Sub-algebras}

We start by considering the possibility that an extended conformal algebra $\mathcal{W}'$ contains a sub-algebra $\mathcal{W}$ inside it. If that is the case, a subset of the Jacobi identities that $\mathcal{W}$ has to satisfy are also satisfied by the larger algebra $\mathcal{W}'$. In particular, if the two algebras share a set of Jacobi identities that on its own is able to constrain the values of the central charge for the smaller one, then the larger algebra can at most exist for those values of $c$. This can be formalized in the following result:
\begin{result}
    Let $\mathcal{W}$ and $\mathcal{W}'$ be two $\mathcal{W}$-algebras consistent for the sets of central charges $\mathcal{C}$ and $\mathcal{C}'$, respectively. If $\mathcal{W}$ is a sub-algebra of $\mathcal{W}'$, then $\mathcal{C}' \subseteq \mathcal{C}$.
    \label{Result_subalgebra}
\end{result}

In particular, if $\mathcal{W}$ is exceptional, then $\mathcal{W}'$ is necessarily exceptional. A similar result also applies to the values of the structure constants involved in those common Jacobi identities.

This statement becomes useful by understanding exactly under what conditions a  $\mathcal{W}$-algebra can be a sub-algebra of a larger one.  It is
not at all true, for example, that if a set of spins $\{\delta_i\}$ is a subset
of a larger set $\{\Delta_i\}$, then $\mathcal{W}(2, \{\delta_i\})$ is a
sub-algebra of $\mathcal{W}(2, \{\Delta_i\})$. Were that the case, the
exceptional nature of $\mathcal{W}(2,8)$ would be incompatible with the genericity of
$\mathcal{W}E_8$, for example.

Determining the structure of the commutators and whether a subset of these can be closed on its own involves knowing both the dimensions and the parity of the generators. For instance, for a general $\mathcal{W}$-algebra whose lowest-spin generator is $W_1$ with dimension $\delta_1$, the right-hand side of the commutator between the modes of $W_1$ only involves quasi-primaries of the conformal families of primaries with even spin and dimension less than $2\delta_1$. This observation alose, together with the results \ref{result_two_gen} and \ref{Result_subalgebra} leads to the following conclusion: 

\begin{result}
Let $\{\Delta_i\}$ be the spins of the generators of a bosonic $\mathcal{W}$-algebra,
let $W_1$ be a generator of lowest spin $\Delta_1 = \min\{\Delta_i\}$, and let
$\{\delta_i\}$ be the even spins of the \emph{remaining} generators. If $\Delta_1 > 6$
and every $\delta_i \geq 2\Delta_1$, then $\mathcal{W}(2,\{\Delta_i\})$ is exceptional.\footnote{The power of this result can be seen in the following silly yet illustrative statement: since $\mathcal{W}(2,8)$ is exceptional, $\mathcal{W}(2, 8, 11, 15, 18, 239572, 10^{300}-1)$ must also be exceptional. However, from this results alone nothing can be said about $\mathcal{W}(2, 8, 10, 12, 14, 239572, 10^{300}-1)$.}
    \label{corollary_gap}
\end{result}

In this way, the result \ref{result_two_gen} should not be seen has being specific to algebras with two generators, but instead to the infinite set of algebras whose lowest spin generator satisfies the fusion rule \eqref{fussion_rule_2g}.

The case of algebras with two generators is special because a single fusion rule, and therefore a single Jacobi identity, is sufficient to prove that the algebra is exceptional. However, for more general algebras, establishing their exceptionality requires more than a single Jacobi identity. The algebra $\mathcal{W}(2,4,5)$ is an example of this, where we cannot fix the values of the central charge by analyzing a single Jacobi identity but only by relating all of them \cite{KauschJacobi}. In those cases, introducing an additional odd-spin generator can indeed change the fusion rules involving different fields, and therefore change the form of the respective Jacobi identities. Therefore, for those cases the only way to keep a set of fusion rules invariant is to push all the extra generators beyond the upper bound on the dimension associated with that sub-algebra. This leads to the following result:
\begin{result}
     Let $\mathcal{W}(2, \{\Delta_i\})$ be an exceptional algebra. Then $\mathcal{W}(2, \{\Delta_i\} \cup \{\delta_i\})$, where $\min\{\delta_i\} \geq 2\max\{\Delta_i\}$, is also exceptional.
\end{result}
Although these arguments allow us to make general statements about the space of exceptional algebras, they necessarily rely on the spectrum of generators having no dimensions between that of the lowest-spin generator, $\delta_1$ and the upper bound beyond which no fields can appear on the commutators of the lowest-spin generator. In a broad sense, with these considerations we are able to show that algebras with an arbitrary number of conserved currents are exceptional as long as the first generator has spin larger than $6$ and there is a sufficiently large gap between the first and second lowest generators.

To consider the cases where no such gap exists, we must explicitly consider the Jacobi identities of these general algebras. A new difficulty in doing so is that composite primaries appear in the fusion rules, complicating the spectrum of primaries that appear in the Jacobi identities.

\subsection{Bounds from general Jacobi identities}
\label{ssec:generalbounds}

We now turn our attention to general $\mathcal{W}$ algebras with an arbitrary number of generators of arbitrary spin and analyze particular Jacobi identities. Our analysis is an extension of what was done for the case of two generators in Section \ref{section_twog}. In that case, we saw from the study of a single Jacobi identity, that what determined if an algebra was exceptional or not was whether the dimension of the vector space of restrictions, determined by the dimension of a space of polynomials, was larger or equal than 2, the number of unknowns. In this case, we proceed by performing a similar analysis for different Jacobi identities.

In general, for a given identity $(ijl|k)$, we are not solving for a given OPE coefficient. Instead, the quantities that appear are degenerate sums of products of OPE coefficients. Concretely, our unknowns are of the form
\begin{equation}
    \lambda_{ijlk}^n = \sum_p C_{ij}^pD_pC_{lk}^p\,,
\end{equation}
where $n$ is the spin of the primaries $p$. Some of these unknowns are trivially zero due to parity. For instance, $\lambda_{iilk}^n = \lambda_{ijll}^n= 0$ for every odd $n$. In practice, given the identity $(ijl|k)$, the values of $n$ must be below an upper bound fixed by the spins of the generators. Therefore, to count the number of unknowns it suffices to use the counting functions defined in 
\eqref{count1}-\eqref{count2}. Note that in general these unknowns will include the structure constants of composite primaries. 

By defining these unknowns we can re-write the Jacobi identities \eqref{general_jacobi} in the following way 
\begin{equation}
    \sum_{\delta_p} \lambda_{ijlk}^{\delta_p} \sum_{N=\delta_p}^{\delta_i+\delta_j-1} \chi_{\delta_i,\delta_j}^{\delta_l, \delta_k}\left (\delta_p | N-\delta_p \right ) P_{\delta_i \delta_j}^{\delta_k \delta_l}(N| m,n, q) + \text{cyclic}=0\,, 
\end{equation}
where now the sum is not over the primaries $p$, as in \eqref{general_jacobi}, but over the spins $\delta_p$ where primaries appear. In this way, all the possible degeneracies are absorbed in the constant $\lambda_{ijlk}^{\delta_p} $.  By further defining 
\begin{equation}
\label{Jdefs}
    J_{ijlk}^{\delta_p}(m,n,q) \equiv \sum_{N=\delta_p}^{\delta_i+\delta_j-1} \chi_{\delta_i,\delta_j}^{\delta_l, \delta_k}\left (\delta_p | N-\delta_p \right ) P_{\delta_i \delta_j}^{\delta_k \delta_l}(N| m,n, q)
\end{equation}
and noting that for the identity exchange we have 
\begin{equation}
    \lambda_{ijlk}^0= C_{ij}^0C_{kl}^0 = D_{ij}^0D_{kl}^0 = \frac{c^2}{\delta_i \delta_k}\delta_{ij}\delta_{kl} \,,
\end{equation}
we find that the Jacobi identities can be simply written as 
\begin{equation}
    \frac{c^2}{\delta_i \delta_k}\delta_{ij} \delta_{ij}\delta_{kl}J_{ijlk}^{0}(m,n,q)+ \sum_{\delta_p\leq\delta_i+\delta_j-1} \lambda_{ijlk}^{\delta_p}J_{ijlk}^{\delta_p}(m,n,q) +  \text{cyclic}=0\,.
\end{equation}

\medskip

Our strategy will be to consider specific Jacobi identities and extract bounds on the spin of the lowest generator as a function of the number of generators with  spins within a certain window of values. We will do the analysis at the level of counting, leaving implicit that taking the large $c$ limit is often sufficient to establish linear independence of the constraints. Let us make two considerations regarding our approach. 

The first is that, in situations in which the conformal family of the identity does not contribute (when fields do not appear in pairs), the Jacobi identity becomes a homogeneous equation of the unknowns $\lambda_{ijlk}$. Therefore, $\lambda_{ijlk}= 0$ is a consistent  solution for all values of $c$, regardless of the number of constraints. For this reason, it is more powerful to consider identities where the vacuum module appears, which are inhomogeneous, and where increasing the number of constraints is expected to have an effect on the allowed values of the central charge.

The second consideration is that, even though in principle all the fields can be considered as external states in the commutators, having operators of high-spin tends to introduce more unknowns than it does constraints.  Therefore, Jacobi identities where the higher-spin generators are considered on their own are not very constraining. 

In what follows, we will focus on the inhomogeneous identities where the lowest spin generators appears on the commutators, namely $(111|1)$ and $(112|2)$.

\subsubsection*{$(111|1)$}

\begin{figure}
    \centering
    \includegraphics[width=0.6\linewidth]{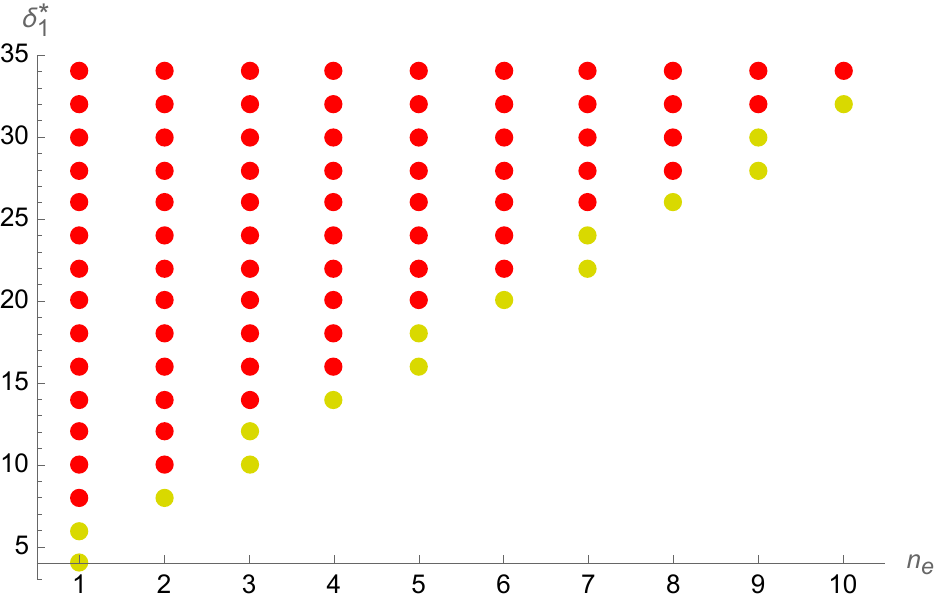}
    \caption{Exceptional algebras (in red) and algebras where the OPE coefficients are fixed but the central charge in not (in yellow) for each value of the spin of the first generator $\delta_1^*$ and the number of even spin values in the range $[\delta_1,2\delta_1-2]$, $n_e$.}
    \label{boostrap_(111|1)}
\end{figure}

We start by analyzing the Jacobi identity involving only the lowest spin generator. This involves exactly the same polynomials that appear in the case with only two-generators, associated with the vector space \eqref{vector_space_twog}. However, we now have more unknowns $\lambda_1^p \equiv \lambda_{1111}^p$, because there are higher-spin primaries corresponding to other strong generators with spin below $2\delta_1-2$. The identity then takes the form 
\begin{equation}
     \left(\frac{c}{\delta_1}\right)^2 J_{1111}^{0}+ \sum_{\delta_p\leq\delta_i+\delta_j-1} \lambda_{1}^{\delta_p}J_{1111}^{\delta_p}  =0\,,
\end{equation}
where $J_{1111}^{\delta_p}$ is defined in \eqref{Jdefs} and the relevant polynomials $P_{\delta_1}(N)$ are given in \eqref{polinomails_two_generators}.
 Since only even-spin primaries can be exchanged, we have $n_e(\delta_1, 2\delta_1-2)$ unknowns, as defined in \eqref{count1}, with $\mathcal{V}_{\delta_{1}}$ restrictions, as defined in \eqref{vectorspacedim}. We are then led to the following result:
\begin{result}
    If a bosonic $\mathcal{W}$-algebra with lowest spin generator $\delta_1>2$ is such that 
    \begin{equation}
    \label{1111bound}
        \bigg\lfloor{\frac{\delta_1-1}{3}} \bigg\rfloor\ > n_e(\delta_1, 2\delta_1-2)
    \end{equation}
    the algebra is exceptional. 
\end{result}
If the number of restrictions is not strictly bigger than the number of unknowns $u$ but it is exactly equal, the values of the central charge cannot be fixed, but the OPE coefficients $u$ are in principle determined in terms of rational functions of the central charge. We illustrate this in Fig.~\ref{boostrap_(111|1)}, where for every yellow point there are enough restrictions to fix $u$ but not the central charge and for every red point the central charge is fixed and the algebra is exceptional. We therefore have obtained an upper bound $\delta_1^*$ as a function of $n_e$, the number of even spins $\delta_i$ less than $2\delta_1$ for which there exists a generator of the $\mathcal{W}$-algebra.

\subsubsection*{$(112|2)$}

We now focus on the identity $(112|2)$ where $1$ stands for a field with the lowest spin $\delta_1$ and $2$ for a field with the next lowest spin $\delta_2$.\footnote{There can be additional degeneracies at these spins. We are simply choosing one operator at each spin.}
The identity can be written as:

\begin{equation}
    \left ( \frac{c}{\delta_1} \right )
    \left ( \frac{c}{\delta_2} \right )J_0+ \sum_{\delta_p\leq 2\delta_1-2}\lambda_{1122}^{\delta_p}J_1^{\delta_p}+ \sum_{\delta_p\leq \delta_1+\delta_2-1}\lambda_{1212}^{\delta_p}J_2^{\delta_p} = 0\,,
\end{equation}
where 
\begin{align}
    &J_0 = \sum_{N=2}^{2\delta_1-2}
    \chi_{\delta_1,\delta_1}^{\delta_2,\delta_2}(0|N)\,p_1(N)\,,\\
    &J_1^{\delta_p} = 
    \sum_{N=\delta_p}^{2\delta_1-2}
    \chi_{\delta_1,\delta_1}^{\delta_2,\delta_2}
    (\delta_p|N-\delta_p)\,p_1(N)\,, \\
    &J_2^{\delta_p} = \sum_{N=\delta_p}^{\delta_1+\delta_2-1}
    \chi_{\delta_1,\delta_2}^{\delta_1,\delta_2}
    (\delta_p|N-\delta_p)\,p_2(N)\,,
\end{align}
and 
\begin{align}
    &p_1(N) \equiv p_{\delta_1, \delta_1 , N}(m,n)p_{\delta_2,N, \delta_2}(q,m+n)\,, \\
    &p_2(N) \equiv p_{\delta_2, \delta_1 , N}(q,m)p_{\delta_1,N, \delta_2}(n,q+m) + (-1)^{\delta_1 + \delta_2 - N} p_{\delta_1, \delta_2 , N}(n,q)p_{\delta_1,N, \delta_2}(m,q+n)\,.
\end{align}
Let us consider the vector spaces associated with these polynomials
\begin{align}
    \mathcal{V}_1 =  \{ p_1(N): N= 2,4,..., 2\delta_1-2 \}\,, \\
    \mathcal{V}_2 =  \{ p_2(N): N= \delta_1,..., \delta_1+\delta_2-1 \}\,.
\end{align}
These polynomials and their corresponding vector spaces are generalizations of those presented in Eqs.~\eqref{poli1(iijj)}--\eqref{poli2(iijj)}. In fact, an analysis of the dimension of these vector spaces indicates that, just as we observed in equation \eqref{Vtilde}, 
\begin{equation}
   \dim\mathcal{V}_1 = \dim\mathcal{V}_2 = \delta_1-1. 
\end{equation}
Just as before, the two families of polynomials are linearly dependent and since there are exactly $\delta_1-1$ polynomials $p_1$, these form a natural basis for the system, which might be used as a systematic choice to explicit solve the identity. For the counting argument, however, it is mostly useful to note that the number of constrains grows much faster in this case than in the previous identity. On the other hand, we also have more unknowns since the window of primaries also grows, allowing the presence of composite operators. For the unknowns associated with $J_1$ only even spin primaries can appear, but for the unknowns associated with $J_2$ odd spin generators can be present as well. 

The number of unknowns involved in $(112|2)$ is therefore given by $n_e(\delta_1, 2\delta_1-2) + n(\delta_1, \delta_1+\delta_2-1)$. We are then led to the following result: 

\begin{result}
   If a bosonic $\mathcal{W}$-algebra has a lowest spin generator(s) of spin $\delta_1>2$ and second lowest spin generator(s) with spin $\delta_1<\delta_2<2\delta_1$ such that 
    \begin{equation}
        \delta_1-1>n_e(\delta_1, 2\delta_1-2) + n(\delta_1, \delta_1+\delta_2-1),
        \label{restriction_iijj}
    \end{equation}
    the algebra is exceptional. 
    \label{iijj_general}
\end{result}

\begin{figure}[h]
    \centering
    \includegraphics[width=0.4\linewidth]{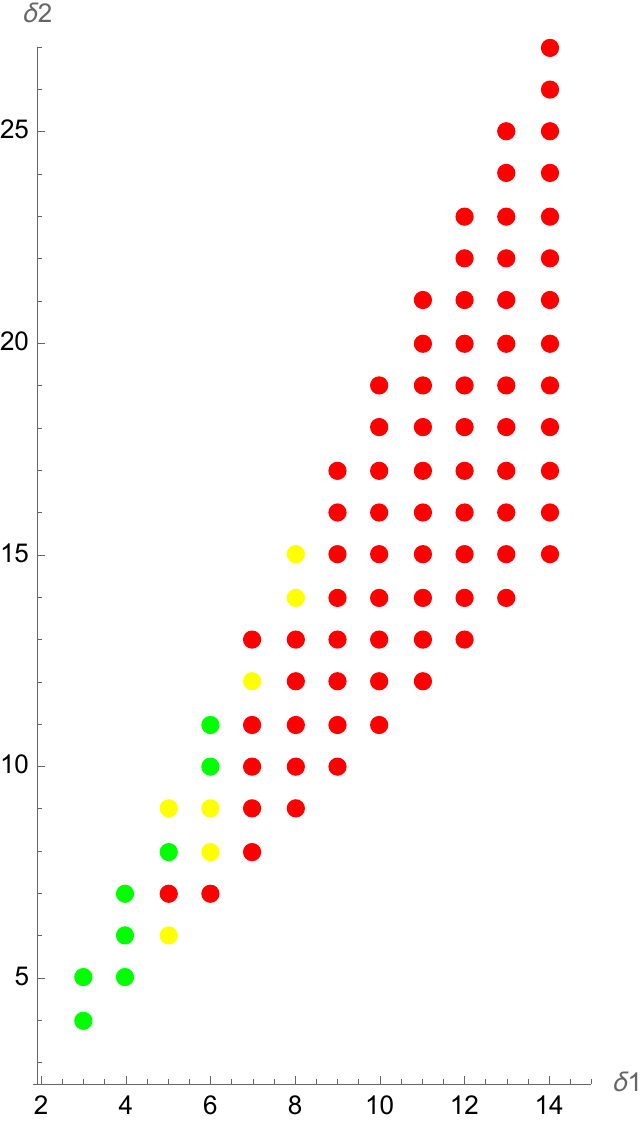}
    \caption{Exceptional algebras (in red), algebras where only the central charge is left unfixed (in yellow) and algebras were also some unknowns are left unfixed (in green) as a function of the spins of the two lightest generators, $\delta_1$ and $\delta_2$.}
    \label{2d_grid}
\end{figure}

In order to get a more intuitive understanding of the consequences of this result we can consider algebras with two generators with distinct spins $(\delta_1, \delta_2)$ with $\delta_1\geq3 $ and $\delta_1<\delta_2<2\delta_1$, and verify for which pairs the condition \eqref{restriction_iijj} is satisfied. Just like we did before, we also consider the cases for which instead of a strict inequality, there is an equality suggesting that all the unknowns are fixed. We will also denote in green cases where some unknowns are left unfixed. The results can be seen in Fig.~\ref{2d_grid}. 

We see that, in this case, for $\delta_1>\delta_1^*=8$ all algebras are expected to be exceptional.

\medskip 

\begin{figure}[h]
    \centering
    \includegraphics[width=0.6\linewidth]{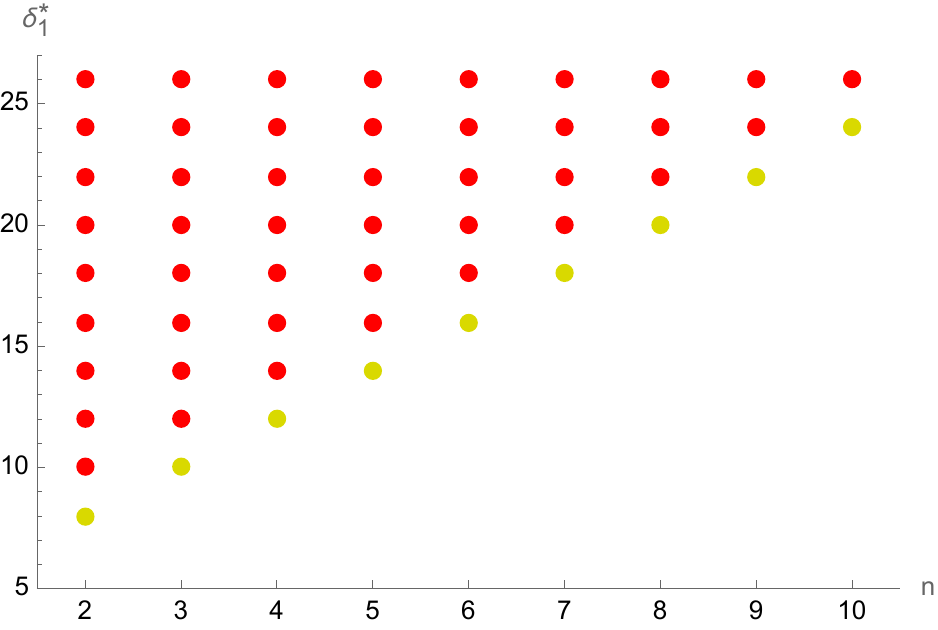}
    \caption{Exceptional algebras (red) and algebras where everything but the central charge is fixed (yellow) as a function of the spin of the first generator $\Delta_1$ and the number of generators less or equal $\delta_1+\delta_2-1$, $n$. This gives an effective upper bound $\delta_1^*$ on the spin of the first generator.}
    \label{fig:boundsngrid}
\end{figure}

We can generalize this analysis, where only two spins are considered, to a general algebra with an arbitrary number of spins and in this way extract more general bounds $\delta_1^*$. In particular, since the Jacobi identity only includes primary fields up with spin less or equal than $\delta_1+\delta_2-1$, it is enough to consider generators with spin up to that value. To do the general analysis, we follow the procedure below:
\begin{enumerate}
    \item Given an integer $n$, corresponding to the number of different spin generators with spin less or equal to $\delta_1+\delta_2-1$, construct an $n$-dimensional grid of values $(\delta_1, \dots, \delta_n)$ with $3\leq\delta_1 \leq \delta_{\rm{max}}$ and $\delta_i<\delta_{i+1}\leq 2\delta_1-2$.
    \item For each element of the grid, check whether the condition \eqref{restriction_iijj} is obeyed, and keep all the cases where it is not (the potentially generic algebras).
    \item Among all the tuples that are kept, find the largest value of $\delta_1$. This value is $\delta_1^*$.
\end{enumerate}   
We present the results of this analysis in Fig.~\ref{fig:boundsngrid}. The upshot is that we get an improved bound on $\delta_1^*$ as a function of $n$, when compared to the $(111|1)$ bound \eqref{1111bound}. In particular, we obtain 
\begin{result}
   If a bosonic $\mathcal{W}$-algebra has a lowest spin generator of spin $\delta_1$ and $n$ generators up to spin $\delta_1+\delta_2-1$, then if 
    \begin{equation}
        \delta_1^* > 2n+4\,,
    \end{equation}
    the algebra is exceptional. 
    \label{boundbygrid}
\end{result}

This result allows us to rule out certain enhanced symmetries for coupled minimal model CFTs as we will explore in detail in Section \ref{sec:applications}. Of course, we would like to achieve a bound that is independent of the number of generators as already proposed in the introduction. It is possible that non-trivially combining constraints from additional Jacobi identities might achieve this, as we will discuss further in the outlook, but we leave this for future work.

\subsection{Reductive algebras and Bowcock-Watts classification}
So far, we have obtained some results which bring us closer to establishing our main conjecture: that there is an upper bound $J'$ on the spin of the first generator beyond the stress tensor in a generic chiral algebra. We have done so in the low-brow/bootstrap approach, which has the advantage of being completely general (given the list of generators), but makes it hard to identify structural properties of the generic algebras as well as to make statements which are independent of the list.

Here, we will review a specific ``high-brow'' assumption which allows for a classification of the possible generator spectra, as well as a key mathematical principle which organizes their origin. In \cite{BowcockWatts_classification}, Bowcock and Watts introduced the so-called \textit{reductive} $\mathcal{W}$-algebras. The reductive property has to do with the structure of the $c\to\infty$ limit.
In particular, working in the normalization of the two-point functions given in \eqref{Wnormalization}, reductivity implies that the structure constants of the algebra have a nice large-$c$ scaling,
\begin{equation}
  C_{ab}^{\mathcal O_r}(c)=O(c^{1-r}),
  \qquad
  \mathcal O_r=:\partial^{n_1}W_{a_1}\cdots
                   \partial^{n_r}W_{a_r}: .
\end{equation}
Here $C_{ab}^{\mathcal O_r}$ is the coefficient of $\mathcal O_r$ in the singular part of the $W_aW_b$ OPE. In particular, the terms nonlinear in the generators are suppressed at large $c$.

This requirement turns out to be intimately tied to Lie algebras. In particular, at large $c$ the commutators essentially linearize, giving rise to a finite-dimensional reductive Lie algebra $\mathfrak g$ formed by the \textit{wedge} elements
\begin{equation}
  \mathfrak g
  = \operatorname{span}\{W^a_m \mid -\delta_a<m<\delta_a\},
  \qquad
  W^a(z)=\sum_{m\in\mathbb Z} W^a_m z^{-m-\delta_a}.
\end{equation}
The central terms vanish on these modes, and the stress tensor modes $L_{-1},L_0,L_1$ generate a distinguished $\mathfrak{sl}_2\subset\mathfrak g$. Each spin-$\delta_a$ generator contributes one $(2\delta_a-1)$-dimensional multiplet to the adjoint of $\mathfrak g$ under this $\mathfrak{sl}_2$.

For the bosonic algebras of interest here, with no spin-one generators and a single spin-two generator, $\mathfrak g$ is simple. The problem of finding the possible spins then reduces to classifying the corresponding $\mathfrak{sl}_2$ embeddings. Generalized Drinfeld--Sokolov reduction gives a construction starting from these Lie algebra data~\cite{Frappat_classification}. For example, for the principal embeddings, the problem reduces to the classification of simple Lie algebras, from which we get the list in Table~\ref{tab:casimir_orders}.
\begin{table}[htbp]
  \centering
  \setlength{\tabcolsep}{14pt}
  \renewcommand{\arraystretch}{1.5}
  \setlength{\aboverulesep}{0pt}
  \setlength{\belowrulesep}{0pt}
  \begin{tabular}{@{}c|l|c@{}}
    $\mathfrak{g}$ & orders of the Casimir invariants & $\delta_{\min}$ \\
    \midrule
    $A_n$        & $2,3,4,\dots,n+1$                 & $3$ \\
    $B_n,\, C_n$ & $2,4,6,\dots,2n$                  & $4$ \\
    $D_n$        & $2,4,6,\dots,2n-2,\; n$           & $4$ \\
    $E_6$        & $2,5,6,8,9,12$                    & $5$ \\
    $E_7$        & $2,6,8,10,12,14,18$               & $6$ \\
    $E_8$        & $2,8,12,14,18,20,24,30$           & $8$ \\
    $F_4$        & $2,6,8,12$                        & $6$ \\
    $G_2$        & $2,6$                             & $6$ \\
  \end{tabular}
  \caption[Casimir invariants of the simple Lie algebras]%
  {Orders of the independent Casimir invariants of each simple Lie algebra,
   which are the conformal dimensions of the generators of the corresponding
   Casimir algebra $\mathcal{W}\mathfrak{g}$. The last column records the
   dimension $\delta_{\min}$ of the lowest generator besides the
   energy--momentum tensor. The classical series are taken with $n \geq 2$ for
   $A_n$, $B_n$ and $C_n$, and $n \geq 4$ for $D_n$, since $D_3 \cong A_3$.}
  \label{tab:casimir_orders}
\end{table}

This is essentially a list of the Casimir algebras, in which we find the spin-eight case $\mathcal{W}E_8$. In reality, the problem is much richer than this, as it involves classifying the aforementioned embeddings, and the small list we presented above quickly becomes several pages long, which can be consulted in \cite{BowcockWatts_classification}. To give an example, the so-called subregular embeddings in $E_6$, $E_7$ and $E_8$ lead to the $\mathcal{W}$-algebras listed in Table~\ref{tab:subregular_spins}. Including the non-principal embeddings with no spin-one generators and a single spin-two generator leaves $8$ as the largest value of $\delta_{\min}$ in the reductive class.
\begin{table}[htbp]
  \centering
  \setlength{\tabcolsep}{14pt}
  \renewcommand{\arraystretch}{1.5}
  \setlength{\aboverulesep}{0pt}
  \setlength{\belowrulesep}{0pt}
  \begin{tabular}{@{}c|l|c@{}}
    subregular orbit & generator spins & $\delta_{\min}$ \\
    \midrule
    $E_6(a_1)$ & $2,3,4,5,6,6,8,9$             & $3$ \\
    $E_7(a_1)$ & $2,4,6,6,8,9,10,12,14$       & $4$ \\
    $E_8(a_1)$ & $2,6,8,10,12,14,15,18,20,24$ & $6$ \\
  \end{tabular}
  \caption{Generator spins for three non-principal embeddings in the
  Bowcock--Watts tables \cite{BowcockWatts_classification}.}
  \label{tab:subregular_spins}
\end{table}

A key property, which we will see in more detail below, is that reductive algebras must actually be \textit{freely generated} at generic $c$, meaning that there are no relations among the ordered normal products of the generators and their derivatives. Indeed, after rescaling the generators by $c^{-1/2}$, only the two-point contractions survive in their singular OPEs as $c\to\infty$. At each fixed weight, the Gram matrix of ordered normal products therefore tends to a nondegenerate Gram matrix obtained by Wick contractions. A relation holding at generic $c$ would make this matrix singular throughout the family.

\subsection{Non-freely generated algebras and the spin-8 conjecture}
In our bootstrap approach, we were able to get by without being super precise about the freely or non-freely generated nature of the $\mathcal{W}$-algebra because we were essentially doing a counting argument. The Jacobi identities are universal, but the number of unknowns clearly depends on how many quasi-primaries are independent. Considering the freely generated case can at most \textit{overcount} the number of independent OPE coefficients for a fixed list of generators. The counting argument carries over whenever the Jacobi constraints being counted remain independent after imposing the null relations.

Nonetheless, given the Bowcock-Watts classification above, it is interesting to get a sense of the space of generic $\mathcal{W}$-algebras which are not reductive. Two simple strategies to produce them are to consider general coset CFTs and to take orbifolds of other algebras.
Consider the well-known diagonal GKO cosets \cite{GKO}
\begin{equation}
    \mathcal{C}_{k,\ell}(\mathfrak{g})
    =
    \frac{\widehat{\mathfrak{g}}_k\oplus\widehat{\mathfrak{g}}_\ell}
         {\widehat{\mathfrak{g}}_{k+\ell}},
\end{equation}
where we keep $\ell$ at a fixed positive integer and take $k$ generic. For simply laced $\mathfrak{g}$ and $\ell=1$, the underlying algebra is the principal $\mathcal{W}$-algebra and is freely generated at generic $k$ \cite{ArakawaCreutzigLinshaw2019}. Already at $\ell=2$ we can get a non-freely generated algebra. The simplest example is the bosonic projection of the $\mathcal{N}=1$ super-Virasoro algebra, which gives the bosonic chiral algebras of the superconformal minimal models at positive integral $k$ \cite{Unifying_coset},
\begin{equation}
    \frac{\widehat{\mathfrak{su}}(2)_k\oplus
          \widehat{\mathfrak{su}}(2)_2}
         {\widehat{\mathfrak{su}}(2)_{k+2}}
    \simeq
    \bigl(\mathrm{SVir}^{\mathcal{N}=1}_{c(k)}\bigr)_{\mathrm{even}},
    \qquad
    c(k)=\frac{3}{2}-\frac{12}{(k+2)(k+4)} .
\end{equation}
At generic $c$, the minimal strong generators have spins $2,4,6$. The last two can be taken to be the primary projections of $:G\partial G:$ and $:G\partial^3G:$, where $G$ is the spin-$3/2$ supercurrent. We can see that these generators satisfy a relation by comparing the vacuum characters, with the factor $q^{-c/24}$ stripped off,
\begin{align}
    \chi_{\pm}(q)
    &=\frac{\displaystyle\prod_{n=1}^{\infty}
                (1\pm q^{n+1/2})}
            {\displaystyle\prod_{n=2}^{\infty}(1-q^n)},
    \qquad
    \chi_{\mathrm{even}}(q)=\frac{\chi_+(q)+\chi_-(q)}{2},
    \\
    \chi_{\mathrm{even}}(q)
      -\chi_{\mathrm{free}}^{(2,4,6)}(q)
    &=-q^{10}+O(q^{11}),
\end{align}
The relation can be traced to the fact that both extra generators are bilinears in the same fermionic field. At the classical level, for example, writing $u=G\partial G$, we have
\begin{equation}
\label{Grelation}
    u\,\partial^2u
    =G(\partial G)\bigl[(\partial G)(\partial^2G)+G\partial^3G\bigr]
    =0 .
\end{equation}
Normal ordering in the quantum theory adds contraction terms. Once the higher bilinears have been expressed in terms of the spin-$2,4,6$ generators, the quantum version of \eqref{Grelation} gives the weight-10 relation \cite[Appendix~A]{deBoerFeherHonecker1994}.

In fact, for the non-freely generated diagonal cosets with one fixed positive integral level, the first generator beyond the stress tensor that we found by exhaustive search has spin at most $6$.\footnote{We believe a proof of this statement should be in reach of readers who are VOA practitioners.}
This is consistent with our counting arguments above. Of course, this cannot be treated as an exhaustive search over all possible non-freely generated $\mathcal{W}$-algebras.

\medskip

A complementary way to build non-freely generated algebras is to take orbifolds of other $\mathcal{W}$-algebras by their outer automorphisms. A very instructive example is the orbifold of the $\mathcal{W}_3$ algebra by its charge conjugation automorphism, under which
\begin{equation}
    T\longmapsto T,\qquad W_3\longmapsto -W_3 .
\end{equation}
Clearly, the spin-3 generator drops out but its spin-6 composite
$P_6=:\!W_3W_3\!:$ survives. In fact, the resulting algebra is of type $\mathcal{W}(2,6,8,10,12)$ at generic $c$ \cite{AlAliLinshaw2017}. The higher generators come from bilinears in derivatives of the same $W_3$ field. To see a relation among the five generators, we can count the vacuum states with an even number of $W_3$ modes. This gives
\begin{equation}
    \chi_{\mathrm{orb}}(q)-\chi_{\mathrm{free}}^{(2,6,8,10,12)}(q)
    =-q^{16}+O(q^{17}),
\end{equation}
so the first relation among the five generators is at weight $16$.
We started with an algebra with two free strong generators, but ended with one with five generators satisfying constraints. This makes it clear how wild the space of such algebras can be.
Nonetheless, among the most well-known non-freely generated examples, we have found none with the leading spin larger than $8$ at generic $c$.

Combining our bootstrap bounds at fixed number of generators, the reductive Bowcock-Watts classification, and an exploration of non-freely generated algebras leads us to reiterate the spin-8 conjecture:
\begin{center}
    \textit{If a generic bosonic chiral algebra has a current beyond the stress
    tensor, its first such current has spin at most $8$.}
\end{center}

We encourage both physicists who are experts in chiral algebras and mathematicians who are experts in vertex operator algebras to attempt to prove or find a counter-example to our conjecture. 
\section{Applications to candidate $c>1$ Virasoro CFTs}\label{sec:applications}

\begin{figure}[htbp]
    \centering
    \begin{tikzpicture}[x=1.6cm,y=1cm]
        \draw[->] (-0.85,0) -- (5.05,0) node[right] {$c$};
        \foreach \N/\x in {4/0,5/2.2,6/4.4} {
            \draw (\x,0.12) -- (\x,-0.10) node[below] {$\N$};
            \foreach \shift in {0.64,0.43,0.28,0.18,0.11,0.06} {
                \draw[black!65] ({\x-\shift},0) -- ({\x-\shift},0.15);
            }
        }
    \end{tikzpicture}
    \caption{Schematic central charges of the coupled minimal-model
    fixed points as $m$ increases at fixed $N$. The ticks approach each
    integer from below.}
    \label{fig:coupled-minimal-accumulation}
\end{figure}
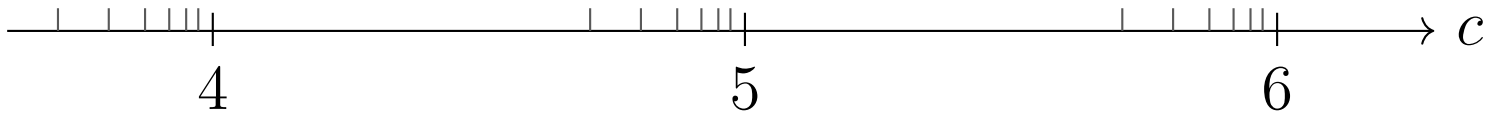

In \cite{Antunes_1}, families of interacting CFTs which are
perturbatively close to tensor products of unitary minimal models
$\mathcal{M}_{m,m+1}$ at large $m$ were constructed. For $N$ coupled
minimal models, the two fully coupled fixed points have central charges
which accumulate at $N$ from below,
\begin{equation}
    \begin{aligned}
    c_\pm(N,m)
    &= N-\frac{6N}{m^2}
       \pm\frac{2\sqrt{3}\,NQ(N)}{m^3\sqrt{P(N)}}+O(m^{-4}),
    \end{aligned}
\end{equation}
where $Q(N)=3(N-4)(N-5)$ and
$P(N)=Q(N)^2/3+(N-1)(N-2)(N-3)$. A priori, these fixed points could
form families of RCFTs accumulating at $c=N$, as is the case, for
example, for the $\mathcal{W}_{N+1}$ minimal models. This possibility is
depicted schematically in Fig.~\ref{fig:coupled-minimal-accumulation}.

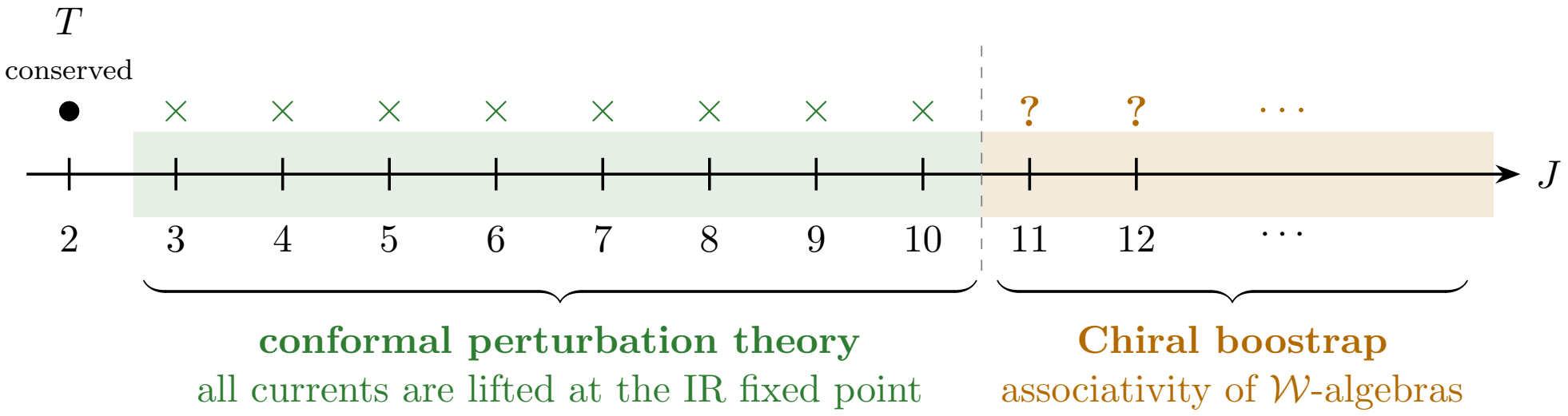
\begin{figure}[h]
    \centering
    \resizebox{0.8\linewidth}{!}{%
\begin{tikzpicture}[x=1.05cm,y=1cm,
  tick/.style={thick},
  lab/.style={font=\small},
]
\fill[okband] (0.6,-0.42) rectangle (8.55,0.42);
\fill[qband]  (8.55,-0.42) rectangle (13.35,0.42);
 
\draw[-{Stealth[length=7pt]},thick] (-0.4,0) -- (13.6,0) node[right,lab] {$J$};
 
\foreach \J in {2,...,12}{
  \draw[tick] (\J-2,-0.16) -- (\J-2,0.16);
  \node[lab,below=6pt] at (\J-2,-0.16) {$\J$};
}
\node[circle,fill=black,inner sep=2pt] at (0,0.62) {};
\node[lab,above=2pt,align=center] at (0,0.72) {$T$\\[-1pt]\scriptsize conserved};
\foreach \J in {3,...,10}{
  \node[okgreen,font=\bfseries] at (\J-2,0.62) {$\times$};
}
\foreach \J in {11,12}{
  \node[qamber,font=\bfseries] at (\J-2,0.62) {?};
}
\node[qamber,font=\bfseries] at (11.4,0.62) {$\cdots$};
\node[lab,below=6pt] at (11.4,-0.16) {$\cdots$};
 
\draw[decorate,decoration={calligraphic brace,amplitude=6pt},okgreen,thick]
  (8.5,-1.05) -- (0.7,-1.05);
\node[okgreen,lab,align=center,anchor=north] at (4.6,-1.35)
  {\textbf{conformal perturbation theory}\\ all currents are lifted at the IR fixed point};
 
\draw[decorate,decoration={calligraphic brace,amplitude=6pt},qamber,thick]
  (13.1,-1.05) -- (8.7,-1.05);
\node[qamber,lab,align=center,anchor=north] at (10.9,-1.35)
  {\textbf{Chiral boostrap}\\ associativity of $\mathcal{W}$-algebras};
 
\draw[dashed,gray] (8.55,-0.95) -- (8.55,1.35);
\end{tikzpicture}%
    }
    \caption{Spins $J$ of the possible conserved currents at the IR fixed points of $N$ coupled minimal models found in \cite{Antunes_1}. Our goal is to show that these CFTs are generic and therefore no extra conserved currents exist. Up to $J^*=10$, conformal perturbation theory shows explicitly that every candidate current acquires an anomalous dimension and is therefore lifted, leaving the stress tensor as the only conserved current \cite{Antunes_1, Antunes2}. Beyond some spin, perturbative computations become impracticable, and the absence of conserved currents can instead be established by constraining the space of $\mathcal{W}$-algebras that could contain them.}
    \label{fig:spin_axis}
\end{figure}

Such RCFTs must have additional conserved currents, since the Cardy
formula \eqref{cardy} implies that there are infinitely many Virasoro
primaries at $c>1$. The anomalous-dimension calculations of
\cite{Antunes_1,Antunes2} lift all the candidate extra
currents through spin $9$ for $N=5,6,7$ and a similar result is expected to hold for all larger values of $N$. The first extra generator, if
present, therefore has spin $J^*\geq 10$ which is precisely
what motivated this work. If the spin-8 conjecture were true, this would
already be enough to rule out a generic extension of the Virasoro
symmetry. This is summarized in Figure \ref{fig:spin_axis}.
 
In the remainder of this section we will see which types of
$\mathcal{W}$-symmetries we can already exclude for the weakly coupled
fixed points using the bounds proved above.

\medskip

First, by the Bowcock--Watts classification \cite{BowcockWatts_classification}, a
nontrivial reductive extension with a unique stress tensor and no spin-1
currents has a first extra generator of spin at most $8$. It follows that
\begin{center}
    \textit{The weakly coupled fixed points cannot have a
    reductive extension of Virasoro.}
\end{center}
This already excludes a large class of well-known extensions.

\medskip

To take advantage of the fact that $c\to N^-$, we define
$c_{\mathrm{currents}}$ from the growth of the vacuum character of the
generic chiral algebra,
\begin{equation}
    \log\chi_{\mathrm{vac}}(e^{-\beta})
    =\frac{\pi^2}{6\beta}\,c_{\mathrm{currents}}
      +o(\beta^{-1}),\qquad \beta\to0^+.
\end{equation}
At a unitary rational point, the corresponding coefficient for the
physical vacuum character is $c\leq c_{\mathrm{currents}}$ because
of potential additional null states. In the familiar minimal series, the rational points approach $c_{\mathrm{currents}}$ from below. If the coupled fixed
points belong to such a series, this identifies
$c_{\mathrm{currents}}=N$ for the candidate family.

For a freely generated algebra with generator spins $s_a$, including
the stress tensor, the vacuum character is given in \eqref{genfunccharact}.
Each generator contributes one unit to $c_{\mathrm{currents}}$, so that
$c_{\mathrm{currents}}=N_{\mathrm{currents}}$. More generally,
\begin{equation}
    N_{\mathrm{currents}}\geq c_{\mathrm{currents}},
\end{equation}
because relations among the generators can reduce the number of states,
as discussed above. For example, the $\mathbb{Z}_2$ orbifold of
$\mathcal{W}_3$ has $c_{\mathrm{currents}}=2$ and
$N_{\mathrm{currents}}=5$. The diagonal coset
$\bigl(\mathrm{SU}(2)_2\times\mathrm{SU}(2)_k\bigr)/\mathrm{SU}(2)_{k+2}$
has generic bosonic algebra $\mathcal{W}(2,4,6)$, so that
$c_{\mathrm{currents}}=3/2$ and $N_{\mathrm{currents}}=3$.

The results derived in Sec.~\ref{ssec:generalbounds} give an upper bound
$J'(N_{\mathrm{currents}})$ on the first extra spin which grows linearly
with the total number of generators. If the candidate algebra is
generically freely generated and the series accumulates at
$c_{\mathrm{currents}}$, we have $N_{\mathrm{currents}}=N$ and therefore
obtain a finite upper bound for each $N$. Here we use the spin gap of the
generic algebra for the rational members of the series.
For example,

\begin{center}
    \textit{For $N=5$ coupled minimal models, an extension from a
    generically freely generated family with $c_{\mathrm{currents}}=5$
    must have its first extra generator at a spin $\delta_1$ with
    $10 \leq J^* \leq \delta_1 \leq J'(5) = 12$.}
\end{center}
Pushing the perturbative calculation through spin $J'(N)$ would let us
rule out such families for progressively larger $N$.

When we loosen the assumption of free generation, a fixed accumulation
point $c_{\mathrm{currents}}=N$ gives us a lower bound on
$N_{\mathrm{currents}}$, whereas to constrain $J'$ we need an upper bound on $N_{\mathrm{currents}}$.
The character argument leaves room for many generators with relations
among them, so the best we can do is a spin bound dependent on
$N_{\mathrm{currents}}$. This motivates the attempt to prove a universal bound on $J'$
independent of the number of generators, even if it is weaker than the
conjectured value $8$. We leave this for future work but will make some additional comments in the outlook.

\section{Conclusions and Outlook}\label{sec:conclusions}
In this paper, we proposed that extended chiral symmetries governing accumulating families of unitary RCFTs cannot have a lightest non-trivial generator with arbitrarily high-spin. In particular, we proved an upper bound on the spin of the first generator for generic $\mathcal{W}$-algebras with a fixed number of generators. We also reviewed the Bowcock-Watts classification of reductive algebras where a maximum first spin of 8 is found for $\mathcal{W}\rm{E}_8$ and scanned over various examples of non-freely generated (and hence non-reductive) algebras where once again no first spin larger than 8 appears. This lead us to propose the spin-8 conjecture: That the first non-trivial generator of a generic bosonic chiral algebra cannot have a spin larger 8.  As a consequence of our upper bounds, we established that the families of CFTs obtained by coupling minimal models and flowing to the interacting IR fixed points cannot have a reductive extended symmetry and more generally cannot have extended symmetries with sufficiently low number of currents. More strikingly, if the spin-8 conjecture holds, the candidate CFTs can only have Virasoro chiral symmetry.

\medskip

There are many interesting open questions to pursue. First, it would be very valuable to try to generalize the counting arguments developed here to sufficiently large mixed correlator systems where the number of unknowns is strictly smaller than the number of constraints, for any number of generators, establishing a global bound on $J'$.  Furthermore it is not even clear whether a \textit{finite} such system exists without assuming a finite number of generators. Determining whether it can is an interesting problem on its own.

Secondly, we have mostly made use of consistency of the chiral algebras, without making much reference to their unitarity and did not at all consider their representation theory. The unitary representation theory of $\mathcal{W}$-algebras in the irrational regime is much more powerful than Virasoro \cite{ConstraintsonhigherspinCFT}. In particular, it is possible to derive lower-bounds on the dimension of the leading non-trivial primaries. It would be interesting to understand whether arguments of this type can be adapted to the candidate Virasoro CFTs and combined with our perturbative knowledge of the spectrum to exclude the complementary scenario of irrational theories with extended symmetry.

Finally, to attack the space of irrational Virasoro CFTs, a very natural tool is the non-chiral bootstrap be it by modular invariance of the torus partition function \cite{Descending,FerragattaRussoVanRees2026} or crossing symmetry of the sphere four-point function \cite{Kousvos:2024dlz,KousvosPiazzaVichi2026}. So far, these studies which explore the full spectrum of the theory have had encouraging but not yet definitive results. It seems intriguing to consider how these studies interact with assumptions and bounds on their chiral sectors.

\paragraph{Acknowledgements}
We thank Chris Beem, Connor Behan, Jin Chen, Scott Collier, Dalimil Mazáč,  Eric Perlmutter, Junchen Rong, Slava Rychkov, Volker Schomerus, Balt van Rees and Gerard Watts for useful discussions. AA is funded by the European Union (ERC, FUNBOOTS, project number 101043588, PI Miguel Paulos). VG acknowledges support from the Funda\c{c}\~ao para a Ci\^encia e a Tecnologia (FCT) through grants \sloppy CEECIND/03356/2022, 2024.00230.CERN and 2023.17511.ICDT, and from the European Union through the Horizon Europe Marie Sklodowska-Curie Staff Exchanges project HeI (HORIZON-MSCA-2023-SE-01-101182937-HeI). Centro de F\'isica do Porto is partially supported by FCT under grant UID04650-FCUP.
\paragraph{AI Disclosure}
We have made use of various versions of Chat GPT (Open AI) and Claude (Anthropic) to help with writing Mathematica code, searching the literature (particularly pre-arXiv) and mild text editing. The authors take full responsibility for the validity of the results and for their scientific interpretation. 

\fussy

\flushbottom

\appendix

%
\providecommand{\st}{^{\star}}

\section{Exceptional $\mathcal{W}(2,\delta)$ solutions}
\label{app:newW2d}
Table~\ref{tab:W2d} lists the solutions of \eqref{Jacobi_twoGenerators} for
$8\le\delta\le20$. For $\delta\le11$ we recover the previously reported
values subject to the sign restriction in the table
\cite{Blumenhagen_paper,Eholzer_representations,HowComplete}. We extend
the direct Jacobi calculation to $\delta\ge12$, where most of the
solutions fall into previously known families, as detailed below.
For $\delta\ge16$ we evaluated the blocks numerically to high precision
with Zamolodchikov's elliptic recursion~\cite{Zamolodchikov:1987recursion} and reconstructed the values
shown in the table.\footnote{Coding up this approach was the most
LLM-intensive part of our work.}
Evaluating the recursion of \cite{Perlmutter:2015iya}
directly at $h_p=0,\delta$ misses the singlet value
$c=-\tfrac{238}{5}$ at $\delta=19$, because degenerate poles collide there.

\begin{table}[h]
  \centering
  \setlength{\tabcolsep}{10pt}
  \renewcommand{\arraystretch}{1.4}
  \setlength{\aboverulesep}{0pt}
  \setlength{\belowrulesep}{0pt}
  \begin{tabular}{@{}c|l@{}}
    $\delta$ & $c$ \\
    \midrule
    $8$  & $\tfrac{21}{22}^{\star},\ -\tfrac{224}{65}^{\star},\ -\tfrac{944}{17},\
            -\tfrac{1015}{2}^{\star},\ 350 \pm 252\sqrt{2}^{\star}$ \\
    $9$  & $-\tfrac{14}{11},\ -\tfrac{208}{35},\ -\tfrac{91}{5},\
            -\tfrac{1206}{19},\ -71$ \\
    $10$ & $\tfrac{8}{35},\ \tfrac{25}{26}^{\star},\ -29^{\star}$ \\
    $11$ & $-\tfrac{36}{13},\ -\tfrac{1826}{23},\ -24$ \\
    $12$ & $-\tfrac{84}{85}^{\star},\ -\tfrac{154}{15},\ -\tfrac{2184}{25},\
            -\tfrac{1144}{7}^{\star},\ -\tfrac{1026}{5}^{\star},\ -95,\
            806 + 468\sqrt{3}^{\star}$ \\
    $13$ & $-\tfrac{209}{7}$ \\
    $14$ & $\tfrac{9}{34}^{\star},\ -\tfrac{26}{95}^{\star},\ \tfrac{14}{15},\
            -\tfrac{2996}{29},\ -41^{\star}$ \\
    $15$ & $0,-\tfrac{104}{17},\ -\tfrac{812}{55},\ -\tfrac{143}{4},\
            -\tfrac{3450}{31},\ -119$ \\
    $16$ & $-\tfrac{11}{38}^{\star},\ 1^{\star}$ \\
    $17$ & $-\tfrac{150}{19},\ -\tfrac{125}{3},\ -\tfrac{4454}{35}$ \\
    $18$ & $\tfrac{52}{55},\ -\tfrac{1258}{65},\ -\tfrac{5004}{37},\
            -53^{\star},\ -143$ \\
    $19$ & $-\tfrac{238}{5}$ \\
    $20$ & $-\tfrac{75}{46}^{\star},\ -\tfrac{100}{21},\ -\tfrac{6200}{41}$ \\
  \end{tabular}
  \caption{Solutions of the $\mathcal{W}(2,\delta)$ Jacobi identity. Entries
    marked $\star$ have $C_{WW}^W\neq0$. Solutions with $(C_{WW}^W)^2<0$ are
    omitted.
    }
  \label{tab:W2d}
\end{table}

Except for the sporadic values at $\delta=8$ and $12$, at each of these central
charges $W$ is a degenerate Virasoro primary $\phi_{r,s}$, so its null vectors truncate
$W\times W$. With $c(p,q)=1-6(p-q)^2/(pq)$ and $c_{1,p}=13-6(p+1/p)$, the
solutions fall into four families:
\begin{itemize}
  \item \emph{Non-diagonal minimal models} \cite{CappelliItzyksonZuber:1987a,Kato:1987}. There are $D$-type models at
    $c(4a+2,\delta/a+2)$ with $a\,|\,\delta$ for which $W$ is a simple current, so
    $C_{WW}^W=0$. There are also $E_6$- and $E_8$-type theories at $c(12,\delta+3)$ and
    $c(30,\delta+5)$.
      \item \emph{Logarithmic algebras at $c_{1,p}$}, with $W=\phi_{3,1}$,
    $\phi_{5,1}$, $\phi_{9,1}$ and $\delta=2p-1$, $6p-2$, $20p-4$. They can be
    seen as different orbifolds of the triplet algebra~\cite{multiplet_Kausch}.
  \item \emph{The $\phi_{n,n}$ series} \cite{Flohr:1992wi}:
    $c=1-8\delta$ for $3\,|\,\delta$, and $c=1-3\delta$ for even $\delta$.
  \item \emph{Sporadic solutions}. At $\delta=8$, the solutions at
    $c=-\tfrac{1015}{2}$ and $350\pm252\sqrt{2}$ were already found
    in \cite{Blumenhagen_paper}. At $\delta=12$, we find sporadic
    Jacobi solutions at $c=-\tfrac{1026}{5}$, $-\tfrac{1144}{7}$,
    and $806\pm468\sqrt{3}$ for which we have found no earlier report.
\end{itemize}
In our scan through $\delta=100$, all solutions found at $\delta\ge13$
have $c\le1$ and are accounted for by the known families above and the
known $\mathcal{W}(2,16)$ algebra at $c=1$ \cite{HowComplete}.
It would be interesting to understand the sporadic spin-$12$ solutions,
in particular the irrational pair, in more detail.


    \bibliography{Bibliography.bib}
\bibliographystyle{JHEP}

\end{document}